%% file: main.tex
\documentclass[10pt,twocolumn]{article}

\usepackage[utf8]{inputenc}
\usepackage[T1]{fontenc}
\usepackage{lmodern}
\usepackage[top=0.75in,bottom=0.8in,left=0.68in,right=0.68in,columnsep=0.22in]{geometry}
\usepackage{amsmath,amssymb}
\usepackage{booktabs}
\usepackage{array,multirow}
\usepackage{graphicx}
\graphicspath{{figures/}}
\usepackage{subcaption}
\usepackage{xcolor}
\usepackage{microtype}
\usepackage{url}
\usepackage{enumitem}
\usepackage{flushend}
\usepackage{tikz}
\usepackage{pgfplots}
\pgfplotsset{compat=1.18}
\usepackage[numbers,sort&compress]{natbib}
\usepackage[
  colorlinks=true,
  linkcolor=blue!55!black,
  citecolor=blue!55!black,
  urlcolor=blue!55!black,
  pdftitle={code-vad: Explainable Pure-Code Streaming Voice Activity Detection in 18 KiB of C99},
  pdfauthor={Jiasheng Zhuang, Yuan-Hang Zhang, Xinghan Chen}
]{hyperref}

\usepackage{titlesec}
\titlespacing*{\section}{0pt}{1.1ex plus 0.3ex minus 0.1ex}{0.6ex plus 0.1ex}
\titlespacing*{\subsection}{0pt}{0.9ex plus 0.2ex minus 0.1ex}{0.4ex plus 0.1ex}

\newcommand{\R}{\mathbb{R}}

\title{\textbf{\texttt{code-vad}: Explainable Pure-Code Streaming Voice Activity Detection in 18\,KiB of C99}}
\author{
  Jiasheng Zhuang (Beining)\textsuperscript{1,*}\qquad
  Yuan-Hang Zhang (sailordiary)\textsuperscript{1}\qquad
  Xinghan Chen (Kirito)\textsuperscript{2}\\[5pt]
  \small \textsuperscript{1}ACI Chinese Fansub Group \qquad \textsuperscript{2}University of Washington\\[2pt]
  \small \texttt{i@dz.ax}\textsuperscript{*} \;\;$\cdot$\;\; \texttt{zhangyuanhang15@mails.ucas.ac.cn} \;\;$\cdot$\;\; \texttt{kirito20@uw.edu} \quad (\textsuperscript{*}Corresponding author)\\[3pt]
  \small Code: \url{https://github.com/cnbeining/code-vad}
}
\date{December 2026}

\begin{document}

\twocolumn[
\begin{@twocolumnfalse}
\maketitle
\begin{abstract}
\input{sections/abstract}
\end{abstract}
\vspace{1.2em}
\end{@twocolumnfalse}
]

\input{sections/01_introduction}
\input{sections/02_related_work}
\input{sections/03_architecture}
\input{sections/04_progression}
\input{sections/05_evaluation}
\input{sections/06_explainability}

\input{sections/07_conclusion}

\bibliographystyle{IEEEtranN}
\bibliography{refs}

\end{document}

%% file: sections/abstract.tex
Modern streaming voice activity detectors (VADs) rely on deep neural networks that ship hundreds of kilobytes to megabytes of opaque weights and external runtimes, making their decisions hard to audit or explain.
We present \texttt{code-vad}, a pure-code, fully inspectable 16\,kHz streaming conversational VAD that achieves state-of-the-art competitive accuracy at under 1\% of Silero~v5's ONNX model weight size---and uses that readability to explain how streaming VAD actually works.
Written in 1,532~lines of standalone C99 with no neural network, external runtime, or per-frame heap allocation, the complete stripped library occupies just 17.9\,KiB (18.3\,kB)---\textbf{0.79\%} of Silero~v5's 2.22\,MiB ONNX weights, \textbf{0.05\%} of its 35.4\,MiB deployed footprint with ONNX Runtime, $17.1\times$ smaller than TEN~VAD's core library ($90.3\times$ deployed), and $2.8\times$ smaller than WebRTC~VAD---and runs causally on 10\,ms frames at a pure-C real-time factor of 0.00125 ($801\times$ real-time on one core).
All learned state reduces to 857 closed-form Gaussian parameters---772 matrix entries quantized to INT8 with 51 FP32 scales alongside 85 FP32 scalars and vectors (1.29\,KiB total, \textbf{0.06\%} of Silero~v5's weights, 61.6\% smaller than FP32)---forming a 13-class regularized QDA scorer in an 8-dimensional Fisher subspace paired with whitened pitch-motion, 8-harmonic phase-vocoder, and minimum-statistics noise cues inside a two-state forward HMM.
On the frozen development split (evaluated against untuned baselines with disclosed \texttt{dev} cue/L5 selection exposure; one-shot sealed holdout evaluation pending), \texttt{code-vad} lowers FA@5\% miss to 0.0777---well below TEN~VAD (0.2508) and WebRTC modes~1 / 2 (0.5624 / 0.4991 at fixed 2.92\% / 5.14\% miss).
It is competitive with Silero~v5 on FA@5\% (0.0777 vs.\ 0.0887) and ROC-AUC (0.9764 vs.\ 0.9684), cuts FA@1\% miss by more than half (0.2407 vs.\ 0.5127), reduces singing false alarms by $2.7\times$ (0.0812 vs.\ 0.2210), and yields shorter measured onset/offset lags (70/60\,ms vs.\ 90/100\,ms on 88/103 vs.\ 109/112 transitions).
By dissecting this readable C99 implementation alongside 2,244-clip external ablations, we explain what drives streaming VAD performance: explicit acoustic invariances, fast-vs.-slow timescale decoupling, and multi-modal class geometry (where 13 spherical Gaussians in 8D recover 72.5\% of the gain from binary LDA to full QDA).
We also verify an edge-case clean-voice failure causally by bidirectional cue substitution (15.3\% to 100.0\% detection) and pinpoint the exact boundary where neural representations still lead (\texttt{real\_world} AUC 0.850 vs.\ 0.902 for Silero~v5 and 0.895 for TEN; multi-talker \texttt{babble} 0.724 vs.\ 0.779 for Silero~v5).

%% file: sections/01_introduction.tex
\section{Introduction}
\label{sec:intro}

Voice activity detection (VAD) sits at the front of telephony, real-time speech recognition, and conversational turn-taking pipelines, running continuously on edge and server CPUs under tight memory and latency budgets.
Classical DSP detectors~\cite{sohn1999statistical,webrtc2011} occupy tens of kilobytes and are straightforward to inspect, yet short-time energy and subband likelihood ratios trigger frequently on singing, music, laughter, and abrupt noise steps at strict false-alarm rates.
Segment-based unsupervised methods such as rVAD~\cite{tan2020rvad} improve noise robustness through two-pass denoising and pitch or spectral-flatness anchoring, but rely on multi-frame lookahead rather than zero-lookahead 10\,ms streaming.

Over the last decade, compact neural VADs---including MarbleNet~\cite{jia2021marblenet}, Silero~VAD~\cite{silerovad2024}, and TEN~VAD~\cite{tenvad2025}---dramatically narrowed this distractor gap across many noise conditions and established the prevailing assumption that competitive conversational VAD requires a deep neural network.
That accuracy came with two steep practical costs: deployment weight (35.4\,MiB for Silero~v5 with ONNX Runtime; 1.58\,MiB for TEN~VAD with its C++ runtime stack) and opacity.
When a neural VAD drops a quiet utterance, rejects a sustained vowel, or fires on compressed broadcast audio, reading hundreds of kilobytes to megabytes of learned weights rarely tells an engineer which acoustic cue failed or how to fix it.

In this work, we challenge that assumption directly.
Following the signal-processing philosophy of RNNoise~\cite{valin2018hybrid} and PercepNet~\cite{valin2020percepnet}, we ask two questions: (1)~can a standalone, pure-code C99 streaming VAD match state-of-the-art neural VADs at under 1\% of Silero~v5's ONNX model weight size, and (2)~by building and inspecting every line of that detector, can we explain \emph{how} modern streaming VAD actually works?
Our answer to both questions is yes, and leads to two primary contributions:

\begin{enumerate}[leftmargin=1.25em,itemsep=2.5pt,topsep=3pt]
\item \textbf{A pure-code, SOTA-competitive streaming VAD in 17.9\,KiB (0.79\% of Silero~v5's ONNX weights).}
We present \texttt{code-vad} (\url{https://github.com/cnbeining/code-vad}), a 1,532-line standalone C99 streaming 16\,kHz conversational VAD (MIT-licensed C99 source, with a zero-dependency Python \texttt{ctypes} wrapper) organized as a strict lower-triangular seven-layer hierarchy (\texttt{L0}--\texttt{L6}) across 27~files with zero sibling coupling.
The complete stripped shared library occupies 17.9\,KiB (18,344\,B; 13.04\,KiB of \texttt{.text+.rodata} in the static archive)---\textbf{0.79\%} of Silero~v5's 2.22\,MiB ONNX weight file, \textbf{0.05\%} of its 35.4\,MiB deployed footprint, $17.1\times$ smaller than TEN~VAD's core library ($90.3\times$ deployed), and $2.8\times$ smaller than WebRTC~VAD (50.66\,KiB).
All learned parameters reduce to 857 closed-form Gaussian entries---772 matrix entries quantized to INT8 with 51 FP32 scales plus 85 FP32 scalars and vectors (1.29\,KiB total, \textbf{0.06\%} of Silero~v5's weights, cutting the L4 table by 61.6\% over FP32 with near-lossless fidelity)---with no neural network, no external runtime, a flat 10.47\,KiB caller-owned state buffer, zero per-frame heap allocation, and a single-thread pure-C real-time factor of $\texttt{c\_rtf} = 0.00125$ ($801\times$ real-time, 0.12\% of one CPU core).
On the frozen development benchmark (one-shot evaluation on the sealed \texttt{holdout} split remains pending), \texttt{code-vad} reaches 0.0777 FA@5\% miss and 0.9764 ROC-AUC, far ahead of WebRTC~VAD (0.5624 / 0.4991 fixed-point FA in modes~1 / 2) and TEN~VAD (0.2508 FA@5\%).
Against Silero~v5 on \texttt{dev}, 5-fold grouped cross-validation intervals straddle zero on FA@5\% (0.0777 vs.\ 0.0887) and ROC-AUC (0.9764 vs.\ 0.9684), while \texttt{code-vad} cuts FA@1\% miss by more than half (0.2407 vs.\ 0.5127) and reduces singing FA@5\% by $2.7\times$ (0.0812 vs.\ 0.2210).

\item \textbf{A mechanistic explanation of how streaming VAD works---and where acoustic cues stop.}
Because every feature in \texttt{code-vad} carries physical units and the entire statistical head is an analytically solved 857-parameter Gaussian table, we decompose VAD accuracy into three inspectable mechanisms:
(a)~\emph{explicit acoustic invariances} (relative spectral flooring, whitened autocorrelation pitch glide, 8-harmonic phase-vocoder coherence, and a convex Jensen-gap broadband step detector that vanishes for uniform noise rises);
(b)~\emph{timescale decoupling} between fast 10--200\,ms activity gating and slow 0.2--2\,s acoustic texture inside a two-state forward HMM~\cite{rabiner1989tutorial}; and
(c)~\emph{multi-modal class geometry} in an 8-dimensional Fisher LDA subspace~\cite{fisher1936use,friedman1989regularized}, where 13 regularized Gaussians cut external-validation matched-miss FA@5\% from 0.2490 (binary hyperplane) to 0.1460 (with 13 spherical Gaussians already recovering 72.5\% of that drop, and per-class covariances tightening talking boundaries against broad tonal distractors).
We further demonstrate direct causal debugging: on a clean consonant-free synthetic voice rejected by \texttt{code-vad} (row~33), reading class responsibilities points straight to \texttt{singing} misattribution, which bidirectional cue substitution reverses from 15.3\% to 100.0\% detection.
Finally, category disaggregation and nonlinear-capacity ablations pinpoint the exact boundary where neural models still lead: cluttered \texttt{real\_world} scenes and multi-talker \texttt{babble}.
\end{enumerate}

To keep the resulting C99 code transparent rather than a collection of unexplained constants, we also preserve the 34-row append-only development ledger (\texttt{LEDGER.md}) in Section~\ref{sec:progression}.
Built through an iterative heuristic-learning workflow~\cite{weng2026beating}---refining explicit DSP code against fixed evaluation gates, diagnostic probes, and periodic leave-one-out pruning---this archive records both the architectural changes that moved accuracy from 0.7348 to 0.0777 FA@5\% (and shrank the stripped library by 32\% to 17.9\,KiB via near-lossless INT8 L4 quantization and compact ELF packaging) and six plausible acoustic or modeling methods that failed to transfer end-to-end.

The rest of the paper is organized as follows.
Section~\ref{sec:related} reviews classical, hybrid, and neural VADs and defines the conversational foreground task.
Section~\ref{sec:arch} details the seven-layer C99 architecture, acoustic features, INT8 L4 scorer, and L5 HMM.
Section~\ref{sec:progression} summarizes the iterative design ledger and method-level negative results that shaped the final code.
Section~\ref{sec:eval} presents the \texttt{dev} benchmark, category disaggregation, external-validation ablations, and runtime measurements.
Section~\ref{sec:explainability} analyzes L4 geometry, causal cue substitution, and open limitations, and Section~\ref{sec:conclusion} concludes.

%% file: sections/02_related_work.tex
\section{Background and Related Work}
\label{sec:related}

Voice activity detection (VAD) has been a standard front-end to speech coding, noise suppression, and automatic speech recognition since the 1970s.
Early telecommunications detectors combined short-time energy, zero-crossing rate, and linear prediction parameters, as standardized in ITU-T G.729 Annex~B~\cite{benyassine1997g729b} for 10\,ms discontinuous transmission.
Sohn, Kim, and Sung~\cite{sohn1999statistical} replaced heuristic thresholds with a statistical likelihood-ratio test (LRT) under a complex Gaussian spectral model, combining Ephraim--Malah decision-directed \emph{a priori} SNR estimation~\cite{ephraim1984speech} with a two-state Markov hangover scheme.
Later statistical methods strengthened noise estimation and temporal aggregation: Martin~\cite{martin2001noise} introduced minimum statistics to track non-stationary noise floors without a speech-decision feedback loop, and Ram{\'\i}rez et~al.~\cite{ramirez2004efficient} averaged long-term spectral divergence across multi-frame windows to detect weak speech at low SNR.
In open-source deployments, WebRTC~VAD~\cite{webrtc2011} models six subband log-energies with per-band Gaussian mixtures, while rVAD~\cite{tan2020rvad} pairs two-pass denoising with pitch or spectral-flatness anchoring and segment-level thresholding in an unsupervised pipeline.
Classical detectors are compact and straightforward to audit, but energy and subband-LRT cues often trigger on singing, music, laughter, or tonal machinery at strict false-alarm targets, and segment-based methods such as rVAD rely on multi-frame lookahead rather than zero-lookahead 10\,ms streaming.

Compact neural networks reduced distractor false alarms by learning spectral-temporal context directly from labeled audio.
MarbleNet~\cite{jia2021marblenet} applies a 1D time-channel separable convolutional network to MFCC inputs with 88k parameters.
In streaming 16\,kHz production pipelines, Silero~VAD~\cite{silerovad2024} (distributed as an ONNX or PyTorch model of roughly 2.2\,MiB, paired with ONNX Runtime or PyTorch) and TEN~VAD~\cite{tenvad2025} (a compact native C++ library linked against standard C++ runtime libraries) achieve strong frame-level ROC curves in real time.
Both systems ship opaque learned weights whose errors are hard to attribute to specific acoustic mechanisms, and ONNX-hosted deployments carry tens of megabytes of runtime overhead.
Between hand-tuned DSP and end-to-end neural models sits the hybrid speech-processing approach of RNNoise~\cite{valin2018hybrid} and PercepNet~\cite{valin2020percepnet}, which use perceptual filterbanks and pitch analysis so that a small learned stage estimates only the quantities that are hard to hand-tune.
RNNoise also exposes a joint VAD output trained alongside 48\,kHz noise-suppression gains; here we benchmark against dedicated 16\,kHz streaming VADs (WebRTC, Silero~v5/v6, and TEN) and push the hybrid division further by replacing the neural stage with an INT8-quantized 857-parameter closed-form Gaussian classifier (1.29\,KiB) and a two-state forward HMM in 17.9\,KiB of standalone C99.

Evaluating VADs consistently requires stating what counts as speech.
In practice, streaming detectors face two distinct operating definitions: \emph{any-vocal} detection, which triggers on any voice energy including singing and background chatter, and \emph{conversational foreground} detection, which tracks an active near-field talker while rejecting music, singing, laughter, and ambient noise.
We target the conversational foreground task needed for turn-taking, endpointing, and barge-in.
Accordingly, singing is labeled as non-speech in both training and evaluation, because musical vocals carry sustained, high-SNR harmonic energy that must not falsely trigger an ASR or dialogue endpoint.
Multi-talker babble is evaluated separately from stationary noise and music, because only the foreground speaker is labeled while background talkers are real audible speech.

%% file: sections/03_architecture.tex
\section{System Architecture}
\label{sec:arch}

The complete \texttt{code-vad} library occupies 1,532~lines of C99 across 27~files (26 under \texttt{src/} plus \texttt{include/code\_vad.h}). Compiled with \texttt{-O2} on the per-bin and scoring layers (\texttt{L0}--\texttt{L2}, \texttt{L4}) and \texttt{-Os} elsewhere, with \texttt{-fno-asynchronous-unwind-tables}, a symbol version script exporting only \texttt{code\_vad\_*}, and \texttt{-z noseparate-code} (retaining RELRO), the stripped shared library is 17.9\,KiB (18,344~bytes; 13.04\,KiB of \texttt{.text+.rodata} in \texttt{libcode\_vad.a}). Per-instance state fits in a caller-owned 10,720-byte (10.47\,KiB) buffer (\texttt{code\_vad\_state\_size}), and \texttt{code\_vad\_push\_frame} performs zero heap allocation.

We structure the code as a strict lower-triangular dependency structure matrix (DSM), $\text{L0} \to \text{L1} \to \text{L2} \to \text{L3} \to \text{L4} \to \text{L5} \to \text{L6}$, shown in Figure~\ref{fig:arch}. Every source file includes only its own header and strictly lower layers; sibling includes within a layer are forbidden, leaving zero \texttt{L2}-to-\texttt{L2} or \texttt{L3}-to-\texttt{L3} coupling. Only \texttt{L6} includes \texttt{code\_vad.h} and passes \texttt{noise\_floor} outputs to the other \texttt{L3} modules. The target \texttt{make check-dsm} enforces this invariant via text and compiler-preprocessor passes, verified by negative controls covering line splices, digraphs, and build flags. Table~\ref{tab:provenance} summarizes code size, binary footprint, and parameter provenance by layer.

\input{figures/fig_arch}

\subsection{Front-End Analysis (L0--L1)}
\label{sec:arch-frontend}

The detector processes 16\,kHz mono PCM16 in 160-sample (10\,ms) hops. \texttt{L1} (\texttt{frontend.c}) normalizes samples to $[-1, 1)$ and applies a 75\,Hz second-order Butterworth high-pass biquad ($Q = 1/\sqrt{2}$), flushing states below $10^{-20}$ in digital silence to avoid subnormals.

Each hop updates a causal 512-sample (32\,ms) sliding buffer ending at the newest sample, giving zero algorithmic lookahead. A periodic Hann window and \texttt{L0}'s 512-point real FFT (256-point radix-2 complex core) yield 257 complex bins ($\Delta f = 31.25$\,Hz) and one-sided power $P[k] = 2|X[k]|^2/(N\sum w^2)$ applied uniformly across all 257~bins (approximating windowed mean-square power with the factor of two also on DC and Nyquist; DC is attenuated by the 75\,Hz HPF and both DC and Nyquist are excluded from the 20 analysis bands). On clean digital audio, empty bins hold fixed 16-bit rounding residue that would make whitening and log spectra gain-dependent. We add a $-40$\,dB relative floor (\texttt{FLOOR\_REL} $= 10^{-4}$):
\begin{equation}
\tilde{P}[k] = P[k] + \frac{10^{-4}}{257}\sum_{j=0}^{256} P[j]\,,
\label{eq:rel-floor}
\end{equation}
keeping decisions invariant to input level from roughly $-10$ down to $-55$\,dBFS (speech remains detectable down to $-72$\,dBFS). Bins 3--242 (93.8--7593.8\,Hz) are then summed into 20 quasi-logarithmic bands (\texttt{cv\_band\_edge}), narrow across speech formants and wider above 3\,kHz.

\subsection{Instantaneous Acoustic Features (L2)}
\label{sec:arch-l2}

Three independent \texttt{L2} modules extract periodicity, spectral envelope, and onset flux.

\paragraph{Whitened autocorrelation and phase-vocoder pitch (\texttt{pitch.c}).}
To measure harmonicity independently of spectral tilt or level, we locally whiten bins $k \in [2, 96)$ (62.5--3000\,Hz) by dividing $\tilde{P}[k]$ by the mean power over $[\max(k-8,0), k+8]$ ($\pm 250$\,Hz). Mirroring the whitened spectrum to 512~points and taking the real FFT gives the circular autocorrelation $r[m]$. Dividing out the periodic Hann window's circular autocorrelation taper removes window decay:
\begin{equation}
c[m] = \frac{r[m]}{\tfrac{2}{3} + \tfrac{1}{3}\cos(2\pi m / 512)}\,.
\label{eq:hann-acf}
\end{equation}
Searching local peaks of $r[m]$ over lags $m \in [38, 213]$ (75--421\,Hz), applying the taper division~(\ref{eq:hann-acf}) only on local peaks (saving roughly 140 divisions per frame, bit-identical), normalizing by $r[0]$, and clamping to $[0, 1]$ yields \texttt{voicing} and integer lag $m^*$. Comparing $m^*$ with $m_{\text{prev}}$ sets two binary flags: \texttt{glide} when $1 \le |m^* - m_{\text{prev}}| \le 0.08\,m^*$ and $\texttt{voicing} > 0.35$ (conversational pitch motion), and \texttt{held} when $|m^* - m_{\text{prev}}| \le 1$ and $\texttt{voicing} > 0.50$ (sustained notes or hum).

Adjacent integer-lag spacing spans 8.1--45.0~cents over lags 38--213 (worst-case half-step quantization error $\pm 4.1$ to $\pm 22.5$~cents), which is too coarse to separate a single voice from chords or overlapping talkers. When $\texttt{voicing} > 0.40$, we refine $f_0 = f_s / m^*$ with an 8-harmonic phase vocoder~\cite{flanagan1966phase} below 4\,kHz. For harmonic $h \in \{1,\dots,8\}$ with $h f_0 < 4000$\,Hz, we pick the local peak bin $k \in \{k_0-1, k_0, k_0+1\}$ around $k_0 = \mathrm{round}(h f_0 / \Delta f)$ and compute the wrapped phase advance over one hop $H = 160$:
\begin{equation}
\Delta\phi_k = \mathrm{wrap}\!\left(\frac{\arg(X_t[k] X_{t-1}^*[k])}{2\pi} - \frac{k H \bmod 512}{512}\right),
\label{eq:pv-phase}
\end{equation}
with $\mathrm{wrap}(u) = u - \lfloor u + \tfrac{1}{2} \rfloor \in [-\tfrac{1}{2}, \tfrac{1}{2})$. The $h$-th harmonic's fundamental estimate and prominence weight are
\begin{align}
\hat{f}_h &= \frac{k\Delta f + \Delta\phi_k (f_s / H)}{h}\,, \label{eq:pv-freq}\\
w_h &= h^2\,\frac{\tilde{P}[k]}{\mathrm{env}_k + 10^{-20}}\,, \label{eq:pv-weight}
\end{align}
where $\mathrm{env}_k$ is the $\pm 8$-bin power sum (clamped at bin~0) and $h^2$ weights harmonics by inverse frequency-error variance. Harmonics within $6\%$ of $f_0$ form the inlier set $\mathcal{I}$, yielding inlier share $\texttt{fit} = |\mathcal{I}|/8$, weighted inlier pitch $\hat{f} = (\sum_{h\in\mathcal{I}} w_h \hat{f}_h)/(\sum_{h\in\mathcal{I}} w_h)$ (or $f_0$ if $\mathcal{I}=\emptyset$), and RMS harmonic spread in cents ($1200/\ln 2 \approx 1731.2$):
\begin{equation}
\texttt{misfit} = \frac{1200}{\ln 2}\,\frac{1}{\hat{f}}\sqrt{\frac{\sum_{h=1}^{8} w_h (\hat{f}_h - \hat{f})^2}{\sum_{h=1}^{8} w_h + 10^{-20}}}\,.
\label{eq:misfit}
\end{equation}
Restricting both sums (with the same $10^{-20}$ denominator guard when $\mathcal{I}=\emptyset$) to $h \in \mathcal{I}$ gives \texttt{misfit\_in}. Single voices align tightly onto one fundamental, whereas chords and multi-talker babble scatter harmonics across competing pitches.

\paragraph{Spectral envelope, velocity, and flux (\texttt{shape.c}, \texttt{spectral.c}).}
To capture formant structure without gain dependence, \texttt{shape.c} takes $\ln(B_b + 10^{-3}\bar{B})$ ($-30$\,dB relative floor) across the 20 bands and applies an orthonormal DCT-II for cepstral coefficients $c_1,\dots,c_7$ (dropping $c_0$). Their RMS change across a 3-frame (30\,ms) ring buffer gives cepstral velocity \texttt{speed} (capped at 4.0); \texttt{shape.c} also computes the power-weighted log spectral centroid over 94--7600\,Hz. In \texttt{spectral.c}, positive spectral flux (\texttt{flux\_db}) measures the mean positive bin-wise 10\,ms power rise in dB across 250--3500\,Hz.

\subsection{Adaptive Multi-Timescale State (L3)}
\label{sec:arch-l3}

\texttt{L3} holds four stateful modules with zero sibling includes. \texttt{L6} runs \texttt{noise\_floor} first and passes its likelihood ratio (and per-band SNR and speech-band level for \texttt{activity}) to the other three.

\paragraph{Noise floor and Jensen-gap step tracker (\texttt{noise\_floor.c}).}
After a 2-frame initial warmup (\texttt{WARMUP} $= 2$) so the sliding analysis window fills, startup ends after 20 unvoiced frames ($\texttt{voicing} < 0.40$, not \texttt{glide}, not \texttt{held}) or eight filled minimum-statistics sub-windows (1.28\,s), whichever arrives first, so speech-initial streams are not absorbed as noise; digital silence below $10^{-11}$ resets startup. Before any unvoiced frame arrives, the startup floor starts 10\,dB below the running window minimum (\texttt{VOICED\_HEADROOM} $= 10$); once unvoiced frames arrive, the running unvoiced mean is capped at $2\times$ the window minimum (\texttt{START\_SPREAD} $= 2$). Each band is smoothed with factor $0.5$ and tracked by an $8\times 16$-frame (1.28\,s) minimum-statistics window~\cite{martin2001noise} enforcing $N_b \ge 1.5\,M_b$ (\texttt{MIN\_BIAS} $= 1.5$).

From clamped \emph{a posteriori} SNR $\gamma_b = \min(B_b/N_b, 1000)$, we compute the Ephraim--Malah decision-directed \emph{a priori} SNR~\cite{ephraim1984speech} (\texttt{DD\_KEEP} $= 0.85$, $\xi_{\min} = 0.03$):
\begin{multline}
\xi_b(t) = \max\Bigl(0.85\,\gamma_b(t{-}1)W_b(t{-}1)^2 \\
+ 0.15\max(\gamma_b(t) - 1,\, 0),\; 0.03\Bigr)\,,
\label{eq:dd-snr}
\end{multline}
with Wiener gain $W_b = \xi_b/(1+\xi_b)$. Sohn's band log-likelihood ratio~\cite{sohn1999statistical} is $\ell_b = \min(\gamma_b W_b - \ln(1+\xi_b), 20)$, averaged over bands 1--19 (156--7594\,Hz) into frame LLR. Noise retention interpolates from $0.98$ toward $1.0$ via a logistic gate at $\ell_b = 0.5$, and freezes the recursive update at $1.0$ whenever \texttt{pitch->glide} holds and $B_b > N_b$ so active speech does not pull the floor up (steady tones or hum remain unfrozen; once all eight sub-windows are filled, the $1.5\,M_b$ minimum-statistics floor still overrides the freeze if background noise rises).

To follow abrupt broadband noise steps faster than 1.28\,s without tracking speech, we evaluate the profile Gaussian LLR at $\hat{\xi} = \max(g - 1, 0)$ on unclamped band ratios $g_b = B_b/N_b$:
\begin{equation}
\phi(g) = \begin{cases} g - 1 - \ln g & \text{if } g > 1, \\ 0 & \text{otherwise.} \end{cases}
\label{eq:rise-ev}
\end{equation}
With bin-count weights $w_b$ ($\sum_b w_b = 1$), the Jensen gap is
\begin{equation}
G = \sum_{b=0}^{19} w_b \phi(g_b) - \phi\!\left(\sum_{b=0}^{19} w_b g_b\right) \ge 0\,.
\label{eq:jensen-gap}
\end{equation}
When all bands exceed noise ($g_b > 1$), linear terms cancel and~(\ref{eq:jensen-gap}) reduces identically to
\begin{equation}
G = \ln\frac{\sum_{b=0}^{19} w_b g_b}{\prod_{b=0}^{19} g_b^{w_b}} = \ln\frac{\mathrm{AM}(g)}{\mathrm{GM}(g)}\,,
\label{eq:am-gm}
\end{equation}
the noise-relative log spectral flatness defect. An even broadband step gives $G \approx 0$ at any amplitude, whereas speech concentrates energy in formants ($G \gg 0$). Once startup finishes, whenever $G < 0.20$ and mean log rise exceeds $\ln 2$ (3\,dB) for 20 consecutive frames (200\,ms), every band scales up by the exponential of the 20-frame average mean log rise (capped at $+10$\,dB) and resets the open minimum sub-window.

\paragraph{Activity vs.\ Kind timescale split (\texttt{activity.c}, \texttt{context.c}, \texttt{texture.c}).}
Tracking \emph{when} sound starts or stops requires 10--200\,ms response, whereas identifying \emph{what kind} of sound is present requires 0.2--2\,s of modulation statistics:
\begin{itemize}[leftmargin=1.15em, itemsep=1.5pt, topsep=2pt]
\item \texttt{activity.c} outputs seven fast cues from band SNRs $\ln(1 + \min(B_b/N_b, 10^4))$ and speech-band level (281--3281\,Hz): low-band (156--469\,Hz) and mid-band (1156--2750\,Hz) mean log SNR, compressed evidence $e_t = \ln(1 + \max(\text{LLR}_t, 0))$, its 60\,ms max and 120\,ms mean, dB drop below a 15\,dB/s decaying peak (floor $-40$\,dB), and dB rise above the 200\,ms minimum. Only level differences leave this file, canceling input gain. It also tracks three 1\,s dynamics cues (\texttt{depth}, \texttt{depth\_spread}, \texttt{duty}) against a 5\,dB/s peak.
\item \texttt{context.c} tracks the share of pitch-gliding frames at asymmetric per-frame rates (0.12 rise, 0.02 fall), weighted by $q_t = \texttt{cv\_presence}(\text{LLR}_t) \in [0, 1]$, a logistic on $e_t$ (slope 3.0, midpoint 0.5) shifted to zero at $e_t = 0$ and squared to reject low noise ripples.
\item \texttt{texture.c} maintains four 0.2\,s cues (\texttt{misfit}, \texttt{misfit\_in}, \texttt{fit} on voiced frames only, plus \texttt{speed}), seven 0.2\,s fast cepstral means ($c_1$--$c_7$, of which \texttt{L6} selects $c_1$--$c_4$), and ten 0.8\,s sound-only means and variances (7 cepstra, centroid, voicing, flux capped at 6\,dB). Both \texttt{context} and \texttt{texture} update in proportion to $q_t$ and relax during silence ($1 - q_t$) toward rounded neutral training-set priors, leaving the first word after silence unhandicapped.
\end{itemize}

\subsection{Closed-Form Frame Scorer (L4)}
\label{sec:arch-l4}

\texttt{L6} builds a 32-element cue vector $\mathbf{c} \in \R^{32}$: 25 \emph{kind} cues (evidence, glide context, 4 tracked cues, 4 fast cepstral means $c_1$--$c_4$, slow mean voicing and flux, 6 LOO-selected log standard deviations $\tfrac{1}{2}\ln(\sigma^2 + 10^{-4})$, 3 slow activity dynamics, 2 band-averaged SNRs, instantaneous speed and voicing) plus 7 \emph{active} cues (31 distinct scalars, as $e_t$ appears in both blocks with separate standardization).

\texttt{L4} (\texttt{scorer.c}) is stateless and evaluates two closed-form Gaussian classifiers after standardizing and clipping each cue to $\pm 4\sigma$:
\begin{equation}
z_i = \mathrm{clip}\!\left(\frac{c_i - \mu_i}{\sigma_i},\,-4,\,4\right)\,.
\label{eq:std-clip}
\end{equation}
For \texttt{cv\_kind}, $\mathbf{z}_{\text{kind}} \in \R^{25}$ projects onto $d = 8$ regularized Fisher LDA axes~\cite{fisher1936use}, $\mathbf{y} = \mathbf{A}^\top \mathbf{z}_{\text{kind}}$, solved from between-class scatter $\mathbf{B}$ and shrunk within-class covariance $\mathbf{W}_\lambda = 0.95\,\mathbf{W} + 0.05\,\frac{\mathrm{tr}(\mathbf{W})}{25}\mathbf{I}_{25}$. Inside $\R^8$, each of $C = 13$ acoustic classes (6 talking: clean, noisy, reverberant, whisper, flat-pitch, dialogue; 7 non-talking: singing, music, laughter/non-speech, steady noise, impulse, noise step, hum) is a regularized Gaussian~\cite{friedman1989regularized} with shrunk covariance $\tilde{\mathbf{\Sigma}}_c = (1-\alpha)\,\mathbf{I}_8 + \alpha\,\mathbf{\Sigma}_c$ ($\alpha = 0.5$ in the shipped table). Storing inverse Cholesky factors $\mathbf{U}_c = \mathrm{chol}(\tilde{\mathbf{\Sigma}}_c)^{-1}$ (36 packed entries per class) and offsets $o_c = \ln P_c + \sum_{j=1}^{8} \ln (\mathbf{U}_c)_{jj}$ gives
\begin{align}
g_c(\mathbf{y}) &= o_c - \frac{1}{2}\left\|\mathbf{U}_c(\mathbf{y} - \boldsymbol{\mu}_c)\right\|_2^2\,, \label{eq:rda-gauss}\\
\ell_{\text{kind}}(\mathbf{y}) &= \ln\sum_{c=1}^{6} e^{g_c(\mathbf{y})} - \ln\sum_{c=7}^{13} e^{g_c(\mathbf{y})}\,. \label{eq:kind-lse}
\end{align}
For \texttt{cv\_active}, a 7-cue regularized linear discriminant ($0.02$ shrinkage) separates speech from pauses across talking speech classes (including babble clips, which are excluded from \texttt{cv\_kind} but included in \texttt{cv\_active}), $\ell_{\text{act}} = \mathbf{w}_{\text{act}}^\top \mathbf{z}_{\text{act}} + b_{\text{act}}$, weighting non-speech frames within 100\,ms after speech offset by $9\times$ (\texttt{TAIL} $= 9$) for crisp endings.

All parameters in \texttt{scorer.c} are solved analytically by \texttt{eval/m2/fit.py} (zero gradient descent) on the external speaker-disjoint corpus \texttt{vad-train-ext} (2,124 verified WAVs plus cold-start crops, 60 synthetic hums, 60 flat-pitch vocoder copies, and 120 multi-talker dialogues), with normalized class shares giving a $56.2\%$ talking prior in~(\ref{eq:rda-gauss}). To slash parameter storage with near-lossless accuracy, \texttt{fit.py} quantizes the three matrix blocks sequentially into signed 8-bit integers with 51 FP32 scales: the $25\times 8$ LDA projection is quantized per row (25 scales), class centers ($13\times 8$) are fitted on the quantized projection and quantized per class (13 scales), each class's packed 36-element triangular inverse Cholesky factor (\texttt{whiten[13][36]}) is quantized with one per-class scalar scale (\texttt{whiten\_scale[13]}, 13 scales), and \texttt{offset[13]} is recomputed from the quantized diagonals. Together with 64 standardization floats, 13 offsets, 7 active weights, and the scalar bias macro \texttt{ACTIVE\_BIAS} (135 static array floats plus 1 literal = 136 floats), the complete L4 table holds 772 \texttt{int8} entries plus 136 floats in just 1,316~bytes of logical parameter storage (1.29\,KiB---\textbf{61.6\% smaller} than the 3.35\,KiB FP32 table of the same 857 parameters), dequantizing on the fly during inference.

\subsection{Temporal State Machine (L5)}
\label{sec:arch-l5}

Adjacent 10\,ms frames share 22\,ms of audio; summing raw log-odds as i.i.d.\ evidence would saturate immediately. \texttt{L5} (\texttt{temporal.c}) runs a causal two-state forward HMM~\cite{rabiner1989tutorial} over the \emph{talking} state ($p_{\text{start}} = 0.0035$, $p_{\text{stop}} = 0.006$, cold start $L_0 = -2.0$). With activity gate $a_t = \sigma(\ell_{\text{act},t})$ and silence ramp $\rho_t = \min(e_t / 0.05, 1)$, each frame's kind evidence is discounted by \texttt{FRAME\_WORTH} $= 0.06$, boosted up to $4\times$ at new-sound onset by novelty $f_{t-1}$ ($f_0 = 1$, $f_t = f_{t-1}(1 - 0.15\,a_t) + 0.02(1-a_t)(1-f_{t-1})$), clipped to $[-8, 8]$, and gated:
\begin{align}
\tilde{k}_t &= a_t \rho_t \,\mathrm{clip}\!\left(0.06(1 + 3.0\,f_{t-1})\,\ell_{\text{kind},t},\,-8,\,8\right), \label{eq:kind-discount}\\
L_t &= \tilde{k}_t + \ln\frac{(1 - p_{\text{stop}})e^{L_{t-1}} + p_{\text{start}}}{p_{\text{stop}}e^{L_{t-1}} + (1 - p_{\text{start}})}\,. \label{eq:hmm-forward}
\end{align}
Combining both timescales yields $p_t = \sigma(L_t)\,a_t$, smoothed asymmetrically with attack $\alpha_{\text{att}} = 0.70$ and faster release $\alpha_{\text{rel}} = 0.95$, then thresholded with hysteresis:
\begin{align}
s_t &= s_{t-1} + \alpha_t (p_t - s_{t-1})\,, \label{eq:smooth}\\
d_t &= \mathbf{1}\!\left[s_t \ge \tau(d_{t-1})\right], \quad \tau(0) = 0.0675,\;\; \tau(1) = 0.061\,, \label{eq:hyst}
\end{align}
where $\alpha_t = 0.70$ if $p_t > s_{t-1}$ and $0.95$ otherwise. Because $s_t$ combines non-i.i.d.\ frame discounting, the $56.2\%$ class prior, $\sigma(L_t)a_t$, and asymmetric smoothing, it is a ranking and decision score in $[0, 1]$ rather than a calibrated posterior probability; its decision threshold accordingly sits near $0.0675$ rather than $0.5$.

\begin{table*}[t]
\centering
\caption{Layer-by-layer code size, compiled \texttt{.text+.rodata} footprint (\texttt{libcode\_vad.a}), parameter count, and provenance for \texttt{code-vad}. Total stripped shared-library size is 17.9\,KiB (18,344\,B); flat per-instance state is 10,720\,B (10.47\,KiB).}
\label{tab:provenance}
\scriptsize
\setlength{\tabcolsep}{3.0pt}
\begin{tabular}{@{}l>{\raggedright\arraybackslash}p{2.55cm}rrll>{\raggedright\arraybackslash}p{3.75cm}@{}}
\toprule
Layer & Modules & LOC & Size (B) & Params / Constants & Provenance & Role \\
\midrule
\texttt{L0} & \texttt{types, fft, mathx} & 146 & 1,086 & 4 format + 2 tuned & Derived / tuned & 512-pt real FFT, dB/logistic/presence helpers \\
\texttt{L1} & \texttt{frontend} & 119 & 1,020 & 2 fixed + 21 band edges & Derived & 75\,Hz HPF, 32\,ms Hann, $-40$\,dB floor, 20 bands \\
\texttt{L2} & \texttt{pitch, shape, spectral} & 288 & 3,398 & 18 acoustic / feature & Derived / tuned & Whitened ACF, 8-harm.\ PV, 7 cepstra, flux \\
\texttt{L3} & \texttt{noise\_floor, activity, context, texture} & 541 & 3,812 & 10 fixed + 34 tuned + 28 priors & Derived / tuned / priors & Min-stat + EM/Sohn LLR, step tracker, 0.2--2\,s state \\
\texttt{L4} & \texttt{scorer} & 168 & 2,619 & \textbf{772 \texttt{int8} + 136 f.} (1.29\,KiB) + 1 clip & \textbf{Closed-form fitted} & $25{\to}8$ Fisher LDA + 13 Gaussians; 7-cue active LDA \\
\texttt{L5} & \texttt{temporal} & 77 & 485 & 13 scalar rates/thresh. & Tuned (dev + probes) & 2-state forward HMM, novelty gate, hysteresis \\
\texttt{L6}+ABI & \texttt{code\_vad.[ch]} & 193 & 936 & 10 LOO cue indices & Ablation-selected & State wiring, cue assembly, zero-alloc C99 ABI \\
\midrule
\textbf{Total} & \textbf{27 files (26 \texttt{src/} + header)} & \textbf{1,532} & \textbf{13,356} & \textbf{857 fitted (+51 scales) + 143} & \textbf{No neural / SGD} & \textbf{Causal 10\,ms streaming VAD (17.9\,KiB \texttt{.so})} \\
\bottomrule
\end{tabular}
\end{table*}

%% file: figures/fig_arch.tex
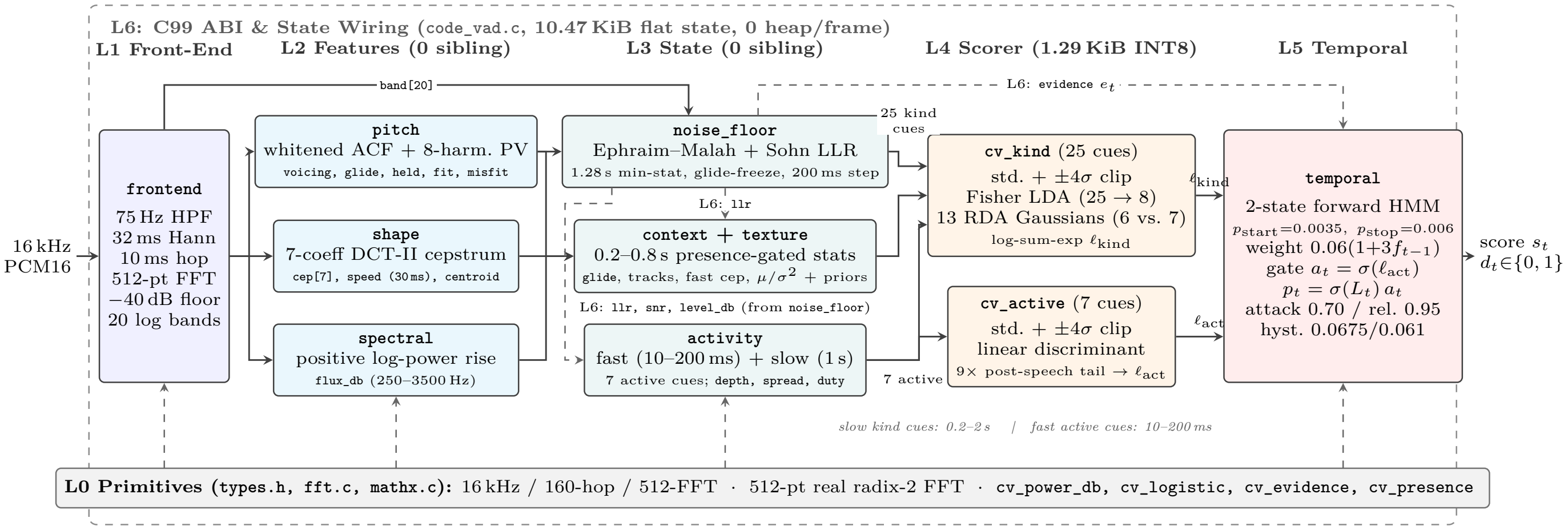
\begin{figure*}[t]
\centering
\resizebox{\textwidth}{!}{%
\begin{tikzpicture}[
  x=1cm, y=1cm,
  >=stealth,
  font=\scriptsize,
  box/.style={draw=black!75, rounded corners=2pt, align=center, inner sep=3.2pt, line width=0.55pt},
  l1/.style={box, fill=blue!6},
  l2/.style={box, fill=cyan!7},
  l3/.style={box, fill=teal!7},
  l4/.style={box, fill=orange!9},
  l5/.style={box, fill=red!7},
  l0/.style={box, fill=black!5, draw=black!55},
  arr/.style={->, line width=0.65pt, draw=black!75},
  darr/.style={->, line width=0.55pt, dashed, draw=black!60},
  lbl/.style={font=\scriptsize\bfseries, text=black!80}
]

\draw[dashed, rounded corners=3pt, draw=black!45, line width=0.55pt]
  (0.95, -1.95) rectangle (19.65, 5.15);
\node[anchor=north west, font=\scriptsize\bfseries, text=black!65]
  at (1.12, 5.08) {L6: C99 ABI \& State Wiring (\texttt{code\_vad.c}, 10.47\,KiB flat state, 0 heap/frame)};

\node[lbl] at (1.98, 4.55) {L1 Front-End};
\node[lbl] at (5.15, 4.55) {L2 Features (0 sibling)};
\node[lbl] at (9.65, 4.55) {L3 State (0 sibling)};
\node[lbl] at (14.25, 4.55) {L4 Scorer (1.29\,KiB INT8)};
\node[lbl] at (18.10, 4.55) {L5 Temporal};

\node[l1, minimum width=1.65cm, minimum height=3.45cm] (fe) at (1.98, 1.72) {%
  \textbf{\texttt{frontend}}\\[3pt]
  75\,Hz HPF\\
  32\,ms Hann\\
  10\,ms hop\\
  512-pt FFT\\
  $-40$\,dB floor\\
  20 log bands
};

\node[l2, minimum width=3.35cm, minimum height=0.98cm] (pitch) at (5.15, 3.15) {%
  \textbf{\texttt{pitch}}\\
  whitened ACF + 8-harm.\ PV\\
  {\tiny \texttt{voicing, glide, held, fit, misfit}}
};
\node[l2, minimum width=3.35cm, minimum height=0.98cm] (shape) at (5.15, 1.72) {%
  \textbf{\texttt{shape}}\\
  7-coeff DCT-II cepstrum\\
  {\tiny \texttt{cep[7], speed (30\,ms), centroid}}
};
\node[l2, minimum width=3.35cm, minimum height=0.98cm] (spec) at (5.15, 0.30) {%
  \textbf{\texttt{spectral}}\\
  positive log-power rise\\
  {\tiny \texttt{flux\_db} (250--3500\,Hz)}
};

\node[l3, minimum width=3.85cm, minimum height=0.98cm] (nf) at (9.65, 3.15) {%
  \textbf{\texttt{noise\_floor}}\\
  Ephraim--Malah + Sohn LLR\\
  {\tiny 1.28\,s min-stat, glide-freeze, 200\,ms step}
};
\node[l3, minimum width=3.85cm, minimum height=0.98cm] (ctx) at (9.65, 1.72) {%
  \textbf{\texttt{context} + \texttt{texture}}\\
  0.2--0.8\,s presence-gated stats\\
  {\tiny \texttt{glide}, tracks, fast cep, $\mu/\sigma^2$ + priors}
};
\node[l3, minimum width=3.85cm, minimum height=0.98cm] (act) at (9.65, 0.30) {%
  \textbf{\texttt{activity}}\\
  fast (10--200\,ms) + slow (1\,s)\\
  {\tiny 7 active cues; \texttt{depth, spread, duty}}
};

\node[l4, minimum width=3.05cm, minimum height=1.55cm] (kind) at (14.25, 2.55) {%
  \textbf{\texttt{cv\_kind}} (25 cues)\\[2pt]
  std.\ + $\pm 4\sigma$ clip\\
  Fisher LDA ($25\to 8$)\\
  13 RDA Gaussians (6 vs.\ 7)\\
  {\tiny log-sum-exp $\ell_{\text{kind}}$}
};
\node[l4, minimum width=3.05cm, minimum height=1.18cm] (active) at (14.25, 0.62) {%
  \textbf{\texttt{cv\_active}} (7 cues)\\[2pt]
  std.\ + $\pm 4\sigma$ clip\\
  linear discriminant\\
  {\tiny $9\times$ post-speech tail $\to \ell_{\text{act}}$}
};

\node[l5, minimum width=2.60cm, minimum height=3.45cm] (temp) at (18.10, 1.72) {%
  \textbf{\texttt{temporal}}\\[3pt]
  2-state forward HMM\\
  {\tiny $p_{\text{start}}{=}0.0035,\; p_{\text{stop}}{=}0.006$}\\
  weight $0.06(1{+}3f_{t-1})$\\
  gate $a_t = \sigma(\ell_{\text{act}})$\\
  $p_t = \sigma(L_t)\,a_t$\\
  attack 0.70 / rel.\ 0.95\\
  hyst.\ $0.0675 / 0.061$
};

\node[l0, minimum width=18.20cm, minimum height=0.54cm] (l0) at (10.30, -1.45) {%
  \textbf{L0 Primitives (\texttt{types.h, fft.c, mathx.c}):}
  16\,kHz / 160-hop / 512-FFT \;$\cdot$\;
  512-pt real radix-2 FFT \;$\cdot$\;
  \texttt{cv\_power\_db, cv\_logistic, cv\_evidence, cv\_presence}
};

\draw[arr] (0.78, 1.72) -- (fe.west);
\node[anchor=east, align=right, inner sep=1pt] at (0.75, 1.72) {16\,kHz\\PCM16};

\draw[arr] (temp.east) -- (19.90, 1.72);
\node[anchor=west, align=left, inner sep=1pt] at (19.93, 1.72) {score $s_t$\\$d_t{\in}\{0,1\}$};

\draw[arr] (fe.east) -- (3.14, 1.72) |- (pitch.west);
\draw[arr] (fe.east) -- (shape.west);
\draw[arr] (fe.east) -- (3.14, 1.72) |- (spec.west);

\draw[arr] (fe.north) -- (1.98, 4.06) -| (9.15, 3.64);
\node[font=\tiny, fill=white, inner sep=1pt] at (5.30, 4.06) {\texttt{band[20]}};

\draw[arr] (pitch.east) -- (nf.west);
\draw[arr] (pitch.east) -- (7.20, 3.15) |- (ctx.west);
\draw[arr] (shape.east) -- (ctx.west);
\draw[arr] (spec.east) -- (7.20, 0.30) |- (ctx.west);

\draw[darr] (nf.south) -- (ctx.north);
\node[font=\tiny, fill=white, inner sep=1pt] at (9.65, 2.44) {L6: \texttt{llr}};
\draw[darr] (8.10, 2.66) -- (8.10, 2.44) -- (7.46, 2.44) |- (act.west);
\node[font=\tiny, fill=white, inner sep=1pt] at (9.65, 1.01) {L6: \texttt{llr, snr, level\_db} (from \texttt{noise\_floor})};

\draw[arr] (nf.east) -- (12.02, 3.15) -- (12.02, 2.95) -- (kind.west |- 0,2.95);
\draw[arr] (ctx.east) -- (12.02, 1.72) -- (12.02, 2.55) -- (kind.west);
\draw[arr] (act.east) -- (12.30, 0.30) -- (12.30, 2.15) -- (kind.west |- 0,2.15);
\node[font=\tiny, align=center, fill=white, inner sep=1pt] at (12.16, 3.58) {25 kind\\cues};

\draw[arr] (act.east) -- (12.30, 0.30) |- (active.west);
\node[font=\tiny, fill=white, inner sep=1pt] at (12.22, 0.04) {7 active};

\node[font=\tiny\itshape, text=black!65] at (13.75, -0.62)
  {slow kind cues: 0.2--2\,s \quad|\quad fast active cues: 10--200\,ms};

\draw[arr] (kind.east) -- (temp.west |- 0,2.55);
\node[font=\tiny, above] at (16.28, 2.55) {$\ell_{\text{kind}}$};
\draw[arr] (active.east) -- (temp.west |- 0,0.62);
\node[font=\tiny, above] at (16.28, 0.62) {$\ell_{\text{act}}$};

\draw[darr] (10.10, 3.64) -- (10.10, 4.06) -- (18.10, 4.06) -- (temp.north);
\node[font=\tiny, fill=white, inner sep=1pt] at (14.25, 4.06) {L6: \texttt{evidence} $e_t$};

\draw[darr] (1.98, -1.18) -- (fe.south);
\draw[darr] (5.15, -1.18) -- (spec.south);
\draw[darr] (9.65, -1.18) -- (act.south);
\draw[darr] (18.10, -1.18) -- (temp.south);

\end{tikzpicture}%
}
\caption{Strict lower-triangular architecture of \texttt{code-vad} (\texttt{L0}--\texttt{L6}, 1,532~LOC). Solid arrows show direct cross-layer data flow; dashed arrows show \texttt{L6} wiring (zero sibling includes in \texttt{L2} or \texttt{L3}, enforced by \texttt{make check-dsm}). Slow acoustic texture (0.2--2\,s) drives the 25-cue closed-form \texttt{cv\_kind} classifier, while fast gain-invariant level differences (10--200\,ms) drive \texttt{cv\_active}; \texttt{L5} fuses both in a causal two-state forward HMM.}
\label{fig:arch}
\end{figure*}

%% file: sections/04_progression.tex
\section{Design Progression and Negative Results}
\label{sec:progression}

Every major architectural milestone in \texttt{code-vad} was built through an iterative heuristic-learning workflow~\cite{weng2026beating}---proposing explicit DSP or statistical code edits, testing them against fixed evaluation gates, and periodically pruning redundant components---and recorded in an append-only experiment ledger on the frozen \texttt{dev} split while keeping \texttt{holdout} sealed.
While this iterative hill-climbing loop is a standard engineering discipline rather than a novel learning algorithm, preserving rejected candidates alongside accepted builds keeps every surviving feature and constant auditable and shows which plausible additions fail to transfer.
Because iterative development introduces selection bias relative to untuned external baselines~\cite{webrtc2011,tenvad2025,silerovad2024}, we report the \texttt{dev}-selection exposure of each phase alongside 5-fold grouped cross-validation and diagnostic probes.
Phase~1 selected L4/L5 constants after coordinate sweeps and a 1{,}200-configuration random search on \texttt{dev}; Phase~2 scored about 160 variants on \texttt{dev}; Phase~2D screened roughly 240 variants; Phase~3 (row~29) evaluated about 500 variants on \texttt{dev} before row~32 re-selected cues and L5 constants on external grouped cross-validation (\texttt{vad-train-ext}) plus roughly 200 probe runs (reading the \texttt{dev} scoreboard five times).

\begin{table*}[t]
\centering
\caption{Progression of \texttt{code-vad} across Phases~0--4 on the frozen \texttt{dev} split alongside external baselines. Full-\texttt{dev} rows are not directly comparable to 5-fold nested held-out CV rows ($\dagger$). Onset/offset lags are median milliseconds on the $\tau_5$ operating point (native decisions for WebRTC). Binary size includes required runtime libraries.}
\label{tab:progression}
\footnotesize
\setlength{\tabcolsep}{5.2pt}
\begin{tabular}{@{}lrrrrrrr@{}}
\toprule
System / Milestone (Ledger Row) & FA@5\% & FA@1\% & ROC-AUC & Sing.\ FA@5 & Bab.\ AUC & On/Off (ms) & Size (KiB) \\
\midrule
WebRTC mode~1 (r3)\textsuperscript{\S} & 0.5624 & --- & 0.7042 & 0.9580 & 0.5195 & 60 / 115 & 50.66 \\
TEN VAD 10\,ms (r6)~\cite{tenvad2025} & 0.2508 & 0.4839 & 0.9187 & 0.8578 & 0.6287 & 80 / 65 & 1{,}617.4 \\
Silero v6 (r9)~\cite{silerovad2024} & 0.1348 & 0.3906 & 0.9643 & 0.5374 & 0.7184 & 80 / 70 & 36{,}161 \\
Silero v5 (r8)~\cite{silerovad2024} & 0.0887 & 0.5127 & 0.9684 & 0.2210 & 0.7790 & 90 / 100 & 36{,}281 \\
\midrule
Phase~0 stub (r1) & 0.7348 & 0.9941 & 0.6728 & 0.8760 & 0.6180 & 10 / 70 & 14.01 \\
Phase~1: LRT + pitch motion (r10)\textsuperscript{*} & 0.1968 & 0.4950 & 0.9466 & 0.3397 & 0.6753 & 70 / 80 & 22.12 \\
Phase~1B: deployment hardened (r13) & 0.2059 & 0.5354 & 0.9445 & 0.3174 & 0.6150 & 70 / 80 & 22.12 \\
Phase~2: final + clamp trim (r19) & 0.1952 & 0.4494 & 0.9483 & 0.3246 & 0.6030 & 70 / 70 & 22.12 \\
Phase~2C: 17-cue ridge, rej.\ (r24)\textsuperscript{$\dagger$} & 0.1890 & 0.4111 & 0.9520 & 0.3215 & 0.6294\textsuperscript{$\ddagger$} & 70 / 70 & --- \\
Phase~2D: 16-cue linear, rej.\ (r27)\textsuperscript{$\dagger$} & 0.1197 & 0.2916 & 0.9713 & 0.1567 & 0.6432\textsuperscript{$\ddagger$} & 80 / 70 & --- \\
Phase~2D: nested cue-sel.\ (r27)\textsuperscript{$\dagger$} & 0.1349 & 0.3097 & 0.9666 & --- & --- & 80 / 90 & --- \\
Phase~3 (13-cl., 36 cues, rej., r29)\textsuperscript{*} & 0.0836 & 0.2016 & 0.9767 & 0.1056 & 0.7478 & 70 / 80 & 26.19 \\
Phase~3 (13-cl., 32 cues, FP32, r32) & 0.0777 & 0.2405 & 0.9764 & 0.0812 & 0.7237 & 70 / 60 & 26.19 \\
\textbf{Phase~4 (32 cues, INT8 L4, r34)} & \textbf{0.0777} & \textbf{0.2407} & \textbf{0.9764} & \textbf{0.0812} & \textbf{0.7239} & \textbf{70 / 60} & \textbf{17.91} \\
\bottomrule
\end{tabular}
\vspace{2pt}
\par\noindent\raggedright\scriptsize
\textsuperscript{\S}\,WebRTC operates at a fixed binary threshold: mode~1 reaches 2.92\% miss (no 1\%-miss point); mode~3 reaches 0.7413 AUC at 10.87\% miss and 0.4087 FA.
\textsuperscript{*}\,L4/L5 constants or cue groups selected directly on \texttt{dev} (row~10: ${\sim}1{,}200$ configs; row~29: ${\sim}500$ variants; row~29 class parameters still come exclusively from \texttt{vad-train-ext}).
\textsuperscript{$\dagger$}\,5-fold grouped nested CV held-out scores (row~24 at 5.49\%/1.13\% held-out miss; row~27 at 5.18\%/1.04\%); row~28 in-sample refit size is 22.13\,KiB (FA@5 0.1054).
\textsuperscript{$\ddagger$}\,Evaluated on the 10 babble clips whose speakers did not appear in the fold's training split.
\end{table*}

Table~\ref{tab:progression} summarizes the trajectory from the Phase~0 baseline stub to the final Phase~4 INT8 detector, and Fig.~\ref{fig:progression} plots the movement in the FA@5\% versus FA@1\% plane.
Three accuracy-improving architectural steps (Phases~1, 2D, and~3) account for the drop from 0.7348 to 0.0777 FA@5\%, interleaved with Phase~1B deployment hardening and Phase~4 near-lossless INT8 compression and ELF packaging down to 17.91\,KiB.

\input{figures/fig_progression}

\subsection{Key Architectural Changes}
\label{sec:breakthroughs}

\paragraph{1. Noise-tracking LLR and whitened pitch motion (Phase~0 $\to$ 1).}
Replacing the Phase~0 energy stub (row~1) with an STFT front-end, minimum-statistics noise tracking~\cite{martin2001noise}, decision-directed per-band log-likelihood ratios~\cite{ephraim1984speech,sohn1999statistical}, and whitened pitch-motion features cut FA@5\% from 0.7348 to 0.1968 and raised ROC-AUC from 0.6728 to 0.9466 in 22.12\,KiB (row~10).
A leave-one-out ablation on the Phase~2 build (row~19) isolates the contribution of each component.
Removing pitch \texttt{glide} produces the largest single degradation: FA@5\% rises by $+0.3152$, FA@1\% by $+0.3466$, and ROC-AUC drops by $-0.0973$.
Spectral \texttt{whitening} ranks second ($+0.1341$ FA@5\%, $-0.0367$ AUC), followed by \texttt{glide-asymmetry} ($+0.1001$ FA@5\%, $+0.2046$ FA@1\%), \texttt{persist} ($+0.0766$ FA@5\%), \texttt{context-gating} ($+0.0442$ FA@5\%), and \texttt{llr-adaptation} ($+0.0428$ FA@5\%, while stretching $\tau_5$ offset lag to 835\,ms).

The same ablation shows a clear trade-off between frame ranking and endpoint timing.
Removing either \texttt{evidence} or \texttt{flux} slightly increases global ROC-AUC ($+0.0066$ and $+0.0034$) while leaving FA@5\% nearly unchanged ($-0.0002$ and $0.0000$).
Without those two cues, however, $\tau_5$ offset lag expands from 60\,ms to 165\,ms (without \texttt{evidence}, with onset lag also rising to 90\,ms) and 135\,ms (without \texttt{flux}).
Fast spectral-change and energy-ratio cues do little to separate sustained speech from music, but they anchor the frame where an utterance begins and ends.

\paragraph{2. Deployment hardening (Phase~1B, rows~11--13).}
Although Phase~1 beat TEN VAD on \texttt{dev} FA@5\%, synthetic and diagnostic probes caught failures on mid-speech stream starts, quiet inputs, and sudden gain changes.
In Phase~1B we added a startup noise guard (row~11), reset context priors to values measured on stationary synthetic noise (row~12), and floored the analysis spectrum at $-40$\,dB below the frame mean (\texttt{FLOOR\_REL=1e-4}, row~13) without retuning L4 or L5 on \texttt{dev}.
Relative to row~10, these changes traded $+0.0091$ FA@5\% (0.1968 to 0.2059) and $-0.0603$ babble AUC (0.6753 to 0.6150) for gain invariance down to about $-55$\,dBFS on clean audio and safe cold starts.

\paragraph{3. Articulatory variance and memoryless gating (Phase~2D, rows~27--28).}
In Phase~2 (row~19), adding broadband-evenness penalties and removing an early $[-4, 6]$ output-logit saturation (which compressed confident non-speech onto the same tail boundary as weak speech) lowered full-\texttt{dev} FA@1\% from 0.5354 to 0.4494 at 0.1952 FA@5\%.
Phase~2C then appeared to reach a linear plateau: fitting a 17-cue ridge logistic head atop the existing stateful envelope reached only 0.1890 nested-CV FA@5\% (row~24), and the accepted Phase~2C build on \texttt{main} (row~26) matched row~21 bit-for-bit on \texttt{dev} (0.1952 FA@5\%, 0.4491 FA@1\%, versus 0.4494 FA@1\% in row~19), retaining only the uniform-band noise lift of row~21 that improved the $+20$\,dB white-noise step probe from 161\,ms to 124\,ms.
Phase~2D broke that plateau by replacing the stateful multiplicative envelope with a memoryless gate and adding running articulatory-variance statistics (\texttt{spread\_sd}, \texttt{ratio\_sd}, \texttt{voicing\_sd}, \texttt{repeat\_sd}).
On 5-fold grouped CV, row~27 reduced held-out FA@5\% from 0.1956 (row~19 held out) to 0.1197 ($-0.0759$ across 5/5 folds) and FA@1\% from 0.4453 to 0.2916, while nested-CV singing FA@5\% fell to 0.1567 (row~19 reached 0.3246 on full \texttt{dev}).
Because the 16 cues and L5 constants were chosen with \texttt{dev} in view over about 240 variants, we re-ran forward cue selection inside each fold; that fairer nested estimate reached 0.1349 FA@5\% and 0.9666 AUC, showing that the Phase~2C plateau belonged to the old gating recipe rather than linear scoring in general.
We still rejected row~27 because a single probe (babble during the first 1.5\,s of a stream, P7) decided 0.935 against a 0.905 ceiling (rows~13 and~19 scored 0.875 and 0.879).
Over 300 probe trials varying thresholds, level gates, and priors could not satisfy P7 without failing stream-start (P1), post-silence onset (P2), or noisy-speech recall (P3/P4).

\paragraph{4. Multi-modal class geometry and Activity$\times$Kind HMM (Phase~3, rows~29--32).}
Non-speech distractors span acoustically distinct regions: singing is harmonic with narrow pitch motion, clicks are broadband impulses, stationary noise is flat, and babble carries overlapping vocal energy.
On row~29's 36-cue Phase~3 setup (which already paired the slow acoustic-class posterior with a separate fast \texttt{active} stream inside a two-state forward HMM~\cite{rabiner1989tutorial}), moving from a single linear hyperplane (0.1398 full-\texttt{dev} FA@5\%) to 13 class-conditional Gaussians in an 8-dimensional Fisher LDA subspace~\cite{fisher1936use,friedman1989regularized} cut FA@5\% by 40\% to 0.0836 (0.7478 babble AUC), while all class means and covariances were fitted strictly on external audio (\texttt{vad-train-ext}) with zero \texttt{dev} frames.
Row~29 (36 cues) was rejected because it regressed on four diagnostic probes (whisper FA 0.071, monotone FA 0.062, babble 0.933, mains hum 0.080).
For row~32, two leave-one-out passes trimmed 49 cues to 32 (removing four more degraded flat-pitch speech), and re-selecting L5 settings on external CV plus about 200 probe runs further reduced full-\texttt{dev} FA@5\% to 0.0777 (0.0766 grouped CV held out), lowered singing FA@5\% to 0.0812, brought $\tau_5$ onset/offset lag to 70/60\,ms (70/70\,ms native) inside a 26.19\,KiB binary, and cleared all probes with zero regressions against rows~13 and~19 (while missing our internal Phase~3 stretch targets of $\text{FA@5} \le 0.070$, $\text{AUC} \ge 0.980$, and babble $\text{AUC} \ge 0.75$ at 0.7237).
Row~33 explicitly qualifies row~32: on the legacy clean, consonant-free two-formant synthetic voice used in regressions A--C up to commit \texttt{e26a948}, row~32 decides only 0.04--0.15 of frames (versus 0.97--0.99 at 10\,dB SNR), whereas Silero~v5 and~v6 decide 0.98--1.00 and 0.68--1.00; restoring that legacy voice into the current test suite fails four assertions.
Replacing the test voice with a real-speech-shaped synthetic stimulus passed \texttt{make check}, leaving clean consonant-free vocalization as an explicit open limitation (analyzed causally in Section~\ref{sec:row33}).

\paragraph{5. Near-lossless INT8 L4 quantization and compact ELF packaging (Phase~4, row~34).}
Quantizing the three L4 matrix blocks (\texttt{axis} per row, \texttt{centre} per class, and packed 36-element \texttt{whiten} per class) sequentially into 772 signed 8-bit integers with 51 FP32 scales slashed the L4 parameter table by \textbf{61.6\%} (3.35\,KiB to 1.29\,KiB, saving 2,112\,B of table storage and helping cut static archive \texttt{.text+.rodata} by 1,335\,B from 14,691\,B to 13,356\,B).
Combined with symbol-version export (\texttt{code\_vad\_*} only), \texttt{-fno-asynchronous-unwind-tables}, and \texttt{-z noseparate-code} (retaining RELRO), the complete stripped shared library shrank by \textbf{32\%} (8,472\,B), from 26,816\,B (26.19\,KiB) down to \textbf{18,344\,B (17.91\,KiB)}.
This huge footprint win comes with effectively lossless accuracy: on a 23\,s synthetic clip, frame probabilities match the FP32 build within a mean $|\Delta p|$ of $6.4\times 10^{-5}$ (max $2.1\times 10^{-3}$), and on \texttt{dev} (row~34), INT8 quantization on all 32 cues matches row~32's FP32 headline scores (0.0777 FA@5\%, 0.2407 vs.\ 0.2405 FA@1\%, 0.9764 ROC-AUC, 0.0812 singing FA@5\%, 0.7239 vs.\ 0.7237 babble AUC) with zero probe regressions.

\subsection{Negative-Result Archive}
\label{sec:negatives}

Six rejected acoustic and modeling methods from the ledger identify recurring architectural failure modes in streaming VAD design.
Table~\ref{tab:negatives} summarizes their quantitative outcomes.

\begin{table*}[t]
\centering
\caption{Six rejected methods from the append-only ledger. Each candidate looked plausible in isolation or on offline diagnostics, yet degraded end-to-end streaming accuracy, latency, or recall.}
\label{tab:negatives}
\footnotesize
\setlength{\tabcolsep}{5pt}
\begin{tabular}{@{}l>{\raggedright\arraybackslash}p{3.4cm}>{\raggedright\arraybackslash}p{4.6cm}>{\raggedright\arraybackslash}p{6.0cm}@{}}
\toprule
Ref. & Rejected Method & Observed Metric Shift & Acoustic / Architectural Cause \\
\midrule
r22--24 & Frame-NLL ridge logistic head atop stateful envelope gate & Train NLL fell $0.2996 \to 0.2626$ while FA@5\% rose $0.1952 \to 0.2465$; envelope-aware fit stalled at $0.1890$ FA@5\% and $110$\,ms offset & Linear frame-NLL re-weighting stalled atop stateful multiplicative gating (direct FA@5 fitting untried) \\
\addlinespace[3pt]
r14 & Noise-relative 40\,ms envelope-change cue & Frame AUC $0.89$ (singing), $0.95$ (music); end-to-end FA@5\% $+0.0165$, offset $100$\,ms, or P1 p90 $237 \to 311$\,ms & Isolated frame separability clashes with stream-start dynamics and monotone recall \\
\addlinespace[3pt]
r24, r30 & High-order cues (170\,ms $f_0$ slope; $6{\times}5$ DCT patch; quadratic activity) & DCT patch matched-miss FA $0.1048 \to 0.1062$; quadratic activity FA@5\% $0.20\text{--}0.46$ & Redundant or over-parameterized once running cepstral and spread variances are present \\
\addlinespace[3pt]
r30 & Unconditioned forward HMM without fast \texttt{active} branch & Singing FA@5\% $0.096\text{--}0.10$, but $\tau_5$ offset lag grew to $280\text{--}390$\,ms & Slow class inertia smears utterance endings without a fast energy-drop gate \\
\addlinespace[3pt]
r31 & Two-cluster 300--3{,}400\,Hz foreground loudness tracker & Babble AUC $0.7237 \to 0.7556$, but \texttt{dev} FA@1\% jumped $0.2343 \to 0.3552$ (FA@5\% $0.0766 \to 0.0850$) & External validation lacked broadcast speech; alternating speakers at unequal levels likely fool loudness clustering \\
\addlinespace[3pt]
Ph.\,4 & Pruning high-order cepstral variances (\texttt{dev\_c6}, \texttt{dev\_c7}) below 32 cues & Dropping both cues (\texttt{19490e2}) raised \texttt{dev} CV FA@5\% by $+0.0031$ and cut \texttt{monotone1} clean recall $0.960 \to 0.914$ & High-order cepstral variance carries clean monotone speech discrimination; INT8 quantization compresses without dropping cues \\
\bottomrule
\end{tabular}
\end{table*}

\paragraph{Frame-NLL linear fitting atop a stateful envelope gate (rows~22--24).}
In Phase~2C, fitting ridge-regularized logistic regression on frame-level negative log-likelihood (NLL) atop the stateful multiplicative envelope showed that linear frame-loss optimization conflicts with low-FA operating points.
At $\lambda=0.003$, training NLL fell from 0.2996 to 0.2626, yet training FA@5\% rose from 0.1952 to 0.2465, forcing inner cross-validation to shrink back toward the starting weights.
Even incorporating the envelope inside the NLL loss (rows~23--24) left held-out FA@5\% at 0.1890 (at 5.49\% miss) and stretched native offset lag to 110\,ms without synthetic weighting (row~24; 80\,ms with 20\% synthetic weighting in row~23), showing that likelihood-fitted linear re-weighting atop the old stateful gating had no route to 0.13 (while direct FA@5 optimization was not tried; Phase~2D subsequently broke through by replacing the gate, cues, and fit together).

\paragraph{Frame-level separation failing end-to-end transfer (row~14).}
A noise-relative 40\,ms envelope-change cue separated speech from singing (0.89 frame AUC) and instrumental music (0.95 frame AUC) in isolation, yet every attempt to wire it into the Phase~2 scorer degraded streaming behavior.
Used as a stillness penalty, it passed grouped CV (dFA@5 $-0.0042$) but broke speech-at-stream-start regression~A, pushed probe~P1 first-decision p90 from 237\,ms to 311\,ms, and cut monotone 10\,dB decision recall from 0.838 to 0.814.
Used as a positive cue alongside or replacing \texttt{flux}, its best FA@1\% form ($-0.0724$) raised FA@5\% by $+0.0165$ and stretched native offset lag to 100\,ms.

\paragraph{Redundant high-order features (rows~24 and~30).}
Higher-order front-end features repeatedly added little or degraded generalization once simple running variances were included.
In Phase~2C (row~24), ten added cues shifted held-out FA@5\% from 0.1956 to 0.1890 (dropping all ten shifted FA@5\% by $+0.0049$, with only \texttt{run} exceeding 0.002 at $+0.0032$), leaving the linear-plus-envelope recipe short of 0.13.
In Phase~3 prototypes (row~30), a vibrato-canceling 170\,ms $f_0$ slope and 40--80\,ms phase-$f_0$ motion improved an early LDA (0.1830 to 0.1416 FA@5\%, singing 0.336 to 0.205), then became redundant once running cepstral statistics entered.
Likewise, an ordered $6{\times}5$ time-frequency DCT patch slightly worsened matched-miss FA (0.1048 without versus 0.1062 with), and a quadratic activity model degraded FA@5\% to 0.20--0.46.

\paragraph{Unconditioned HMM smearing offsets (row~30).}
Replacing the stateful envelope directly with a forward HMM driven only by the slow acoustic-class posterior reduced singing FA@5\% to 0.096--0.10, but pushed $\tau_5$ offset lag to 280--390\,ms.
Without the decoupled fast \texttt{active} branch to register sudden energy drops, the HMM's self-transition inertia held speech decisions open long after an utterance ended.

\paragraph{Two-cluster foreground loudness tracking (row~31).}
To close the babble-AUC gap to Silero~v5 (0.7237 versus 0.7790), we tested a causal two-cluster 300--3{,}400\,Hz foreground-versus-background level tracker in the \texttt{active} branch, active when cluster separation fell under 18\,dB after 2\,s of audio.
Babble AUC rose to 0.7556, but \texttt{dev} FA@1\% jumped from 0.2343 to 0.3552 (and FA@5\% from 0.0766 to 0.0850), failing our 0.25 FA@1\% gate (\texttt{LEDGER.md} row~31).
External validation had predicted no FA@1\% loss because it lacked broadcast speech, where alternating foreground speakers at unequal volumes likely cause loudness clustering to suppress quieter talkers.

\paragraph{Further cue pruning below 32 cues vs.\ INT8 quantization (Phase~4).}
An initial Phase~4 build (commit \texttt{19490e2}) paired INT8 quantization with dropping the two highest-order cepstral standard deviations (\texttt{dev\_c6}, \texttt{dev\_c7}) down to 30 cues.
On \texttt{dev} and probes, however, that combined build raised 5-fold CV FA@5\% by $+0.0031$ and dropped clean monotone speech recall (\texttt{P4 monotone1}) from 0.959 (FP32) to 0.914 (\texttt{LEDGER.md} row~34).
Keeping all 32 cues while quantizing L4 to INT8 (row~34) eliminated both regressions (\texttt{P4 monotone1} recall 0.960; zero probe regressions) while still delivering the exact 17.91\,KiB footprint, cleanly isolating the cue drop as the cause and showing that near-lossless INT8 table quantization is a far stronger compression axis than aggressive cue deletion.

%% file: figures/fig_progression.tex
\begin{figure}[t]
\centering
\begin{tikzpicture}
\begin{axis}[
  width=\columnwidth,
  height=6.2cm,
  xmode=log,
  xmin=0.056, xmax=0.92,
  ymin=0.14, ymax=1.06,
  xtick={0.07, 0.1, 0.15, 0.2, 0.3, 0.5, 0.8},
  xticklabels={0.07, 0.10, 0.15, 0.20, 0.30, 0.50, 0.80},
  ytick={0.2, 0.4, 0.6, 0.8, 1.0},
  xlabel={False alarm rate at 5\% miss (log scale)},
  ylabel={False alarm rate at 1\% miss},
  grid=both,
  major grid style={gray!22},
  minor grid style={gray!10},
  tick label style={font=\scriptsize},
  label style={font=\footnotesize},
  legend style={
    font=\scriptsize,
    at={(0.02,0.98)},
    anchor=north west,
    fill=white,
    fill opacity=0.94,
    draw=gray!45,
    cells={anchor=west},
    inner sep=2.5pt,
  },
]
  \addplot[
    color=orange!75!black,
    densely dashed,
    line width=0.75pt,
    forget plot,
  ] coordinates {
    (0.1952, 0.4494)
    (0.1197, 0.2916)
    (0.0836, 0.2016)
    (0.0777, 0.2407)
  };

  \addplot[
    color=blue!70!black,
    solid,
    line width=1.1pt,
    mark=*,
    mark size=2.2pt,
    mark options={fill=blue!70!black},
  ] coordinates {
    (0.7348, 0.9941)
    (0.1968, 0.4950)
    (0.2059, 0.5354)
    (0.1952, 0.4494)
    (0.0777, 0.2407)
  };
  \addlegendentry{\texttt{code-vad} accepted}

  \addplot[
    only marks,
    mark=diamond*,
    mark size=2.8pt,
    mark options={fill=white, draw=orange!80!black, line width=0.9pt},
  ] coordinates {
    (0.1197, 0.2916)
    (0.0836, 0.2016)
  };
  \addlegendentry{\texttt{code-vad} rejected}

  \addplot[
    only marks,
    mark=square*,
    mark size=2.2pt,
    mark options={fill=red!70!black, draw=red!70!black},
  ] coordinates {
    (0.2508, 0.4839)
    (0.1348, 0.3906)
    (0.0887, 0.5127)
  };
  \addlegendentry{Neural baselines}

  \node[font=\scriptsize, anchor=east, xshift=-4pt, text=blue!70!black]
    at (axis cs:0.7348,0.9941) {Ph.\,0 (r1)};
  \node[font=\scriptsize, anchor=south east, xshift=3pt, yshift=5pt, text=blue!70!black]
    at (axis cs:0.2059,0.5354) {Ph.\,1B (r13)};
  \node[font=\scriptsize, anchor=east, xshift=-4pt, text=blue!70!black]
    at (axis cs:0.1968,0.4950) {Ph.\,1 (r10)};
  \node[font=\scriptsize, anchor=north west, xshift=4pt, yshift=-1pt, text=blue!70!black]
    at (axis cs:0.1952,0.4494) {Ph.\,2 (r19)};
  \node[font=\scriptsize\bfseries, align=center, anchor=south, yshift=10pt, xshift=-2pt, inner sep=1pt, text=blue!70!black]
    (p3lbl) at (axis cs:0.0777,0.2407) {Ph.\,4\\[-1pt]INT8 (r34)};
  \draw[blue!55!black, line width=0.5pt]
    (p3lbl.south) -- (axis cs:0.0777,0.258);

  \node[font=\scriptsize, anchor=west, xshift=4pt, text=orange!75!black]
    at (axis cs:0.1197,0.2916) {Ph.\,2D (r27, rej.)};
  \node[font=\scriptsize, anchor=west, xshift=4pt, yshift=-1pt, text=orange!75!black]
    at (axis cs:0.0836,0.2016) {Ph.\,3 (r29, rej.)};

  \node[font=\scriptsize, anchor=west, xshift=4pt, text=red!70!black]
    at (axis cs:0.2508,0.4839) {TEN};
  \node[font=\scriptsize, anchor=south east, xshift=-2pt, yshift=2pt, text=red!70!black]
    at (axis cs:0.1348,0.3906) {Silero v6};
  \node[font=\scriptsize, anchor=south, yshift=3pt, text=red!70!black]
    at (axis cs:0.0887,0.5127) {Silero v5};

  \draw[->, >=stealth, gray!65!black, line width=0.65pt]
    (axis cs:0.56, 0.25) -- (axis cs:0.36, 0.17);
  \node[font=\scriptsize\itshape, text=gray!60!black, anchor=south]
    at (axis cs:0.52, 0.25) {Lower is better};
\end{axis}
\end{tikzpicture}
\caption{Design trajectory of \texttt{code-vad} on the \texttt{dev} split in the FA@5\% vs.\ FA@1\% plane (log horizontal scale) against untuned neural comparators~\cite{tenvad2025,silerovad2024}. Solid lines connect accepted milestones (rows~1, 10, 13, 19, and~34, 17.9\,KiB INT8); dashed lines trace rejected intermediate designs (Phase~2D row~27 nested CV and Phase~3 row~29) that isolated the mechanisms behind the Phase~3 jump.}
\label{fig:progression}
\end{figure}
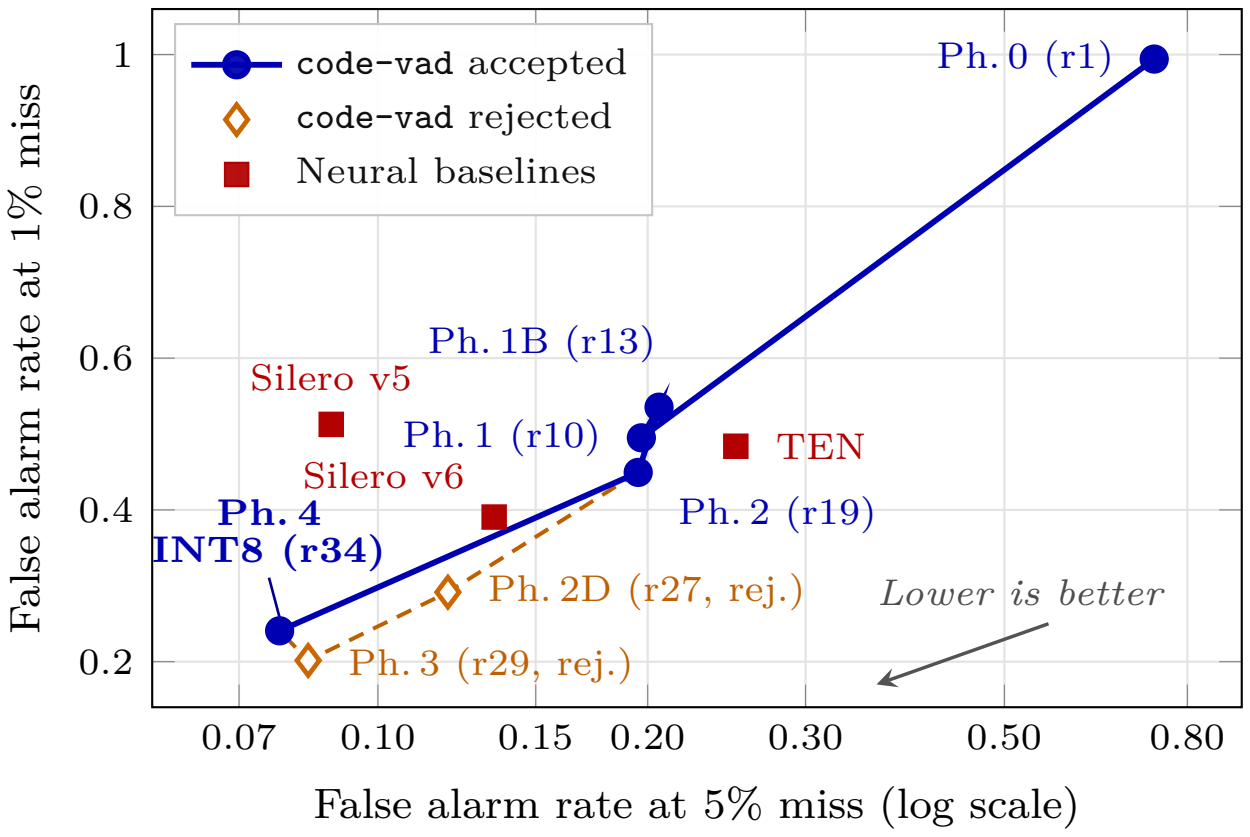

%% file: sections/05_evaluation.tex
\section{Experimental Evaluation and Ablation Studies}
\label{sec:eval}

We evaluate \texttt{code-vad} on the frozen \texttt{dev} split against established streaming VADs, examine performance across audio categories and operating regimes, run controlled geometry and factorization ablations on external data, and measure binary footprint and single-core real-time speed.

\subsection{Corpora, Metrics, and Evaluation Protocol}
\label{sec:eval-setup}

All 857 fitted parameters in \texttt{src/l4/scorer.c} are estimated in closed form on \texttt{vad-train-ext}, an external speaker-disjoint training corpus of 2,124 SHA-256-verified WAV files drawn from LibriSpeech~\cite{panayotov2015librispeech} (Montreal Forced Aligner word timings, pauses $<200$\,ms merged), EARS~\cite{richter2024ears} (whisper and expressive speech), GTSinger~\cite{zhang2024gtsinger} (solo singing), VocalSound~\cite{gong2022vocalsound} (laughter and non-speech vocalizations), MUSAN~\cite{snyder2015musan}, DEMAND~\cite{thiemann2013demand}, and FSD50K~\cite{fonseca2022fsd50k}. Training augments these files with cold-start crops, 60 synthetic harmonic hums, 60 flat-pitch vocoder copies, and 120 multi-talker dialogues. No \texttt{dev} or \texttt{holdout} frame enters the L4 parameter fit. For controlled ablations without \texttt{dev} frames, we run 3-fold speaker- and source-grouped cross-validation inside \texttt{vad-train-ext} plus the 120 synthesized dialogues (\texttt{EXT-VAL}: 2,244 validation clips, 2,975,175 frames across the 11 \texttt{MIX} classes, while cold-start crops, synthetic hums, and flat-pitch copies enter training folds only). The fixed \texttt{MIX} weighting normalizes positives to a 50/50 balance with negatives (0.35 \texttt{speech\_clean}, 0.35 \texttt{speech\_noisy}, 0.30 \texttt{dialogue} positives; 10 non-speech/pause classes summing to 1.0; whisper recall and babble AUC scored separately). Two safeguards keep \texttt{EXT-VAL} unbiased across folds: ROC-AUC uses tie-averaged mid-ranks, and \texttt{MIX} denominators are fold-isolated so that fold~$k$'s thresholds $\tau_5$ and $\tau_1$ use only training-fold ($\text{fold}\neq k$) weights while validation scoring uses fold~$k$'s weights (shifting \texttt{full\_nd8} pooled AUC by $<0.0002$ and FA@5\% from $0.1368$ at $5.27\%$ miss to $0.1358$ at $5.35\%$ miss). Because \texttt{EXT-VAL} also guided cue selection, class shares, and L5 tuning in row~32 (\texttt{LEDGER.md} row~32), it is free of \texttt{dev} data rather than independent of model selection.

Benchmarking against external baselines uses a read-only external benchmark (\texttt{vad-bench}) verified by SHA-256 before every run (\texttt{2c2786c2d2cb}). The \texttt{dev} split comprises 88~clips (24.66~min) built from LibriSpeech \texttt{dev-clean}~\cite{panayotov2015librispeech} (MFA alignments), DEMAND~\cite{thiemann2013demand} (\texttt{DWASHING}, \texttt{TCAR}, \texttt{NRIVER}), MUSAN~\cite{snyder2015musan}, FSD50K~\cite{fonseca2022fsd50k}, OpenSLR SLR28 real room impulse responses~\cite{ko2017study}, \texttt{vocadito}~\cite{bittner2021vocadito}, and VoxConverse~\cite{chung2020voxconverse} (\texttt{dev} RTTM v0.3, 200\,ms pause merge). The headline pool holds 73~clips partitioned into 54 speaker- and source-disjoint groups (58,594 speech frames and 65,623 non-speech frames; $3.85\times 10^9$ positive--negative pairs). The remaining 15 multi-talker babble clips (13,654 speech frames and 10,066 non-speech frames at 10, 5, and 0\,dB SNR) are scored separately so overlapping background talkers are not counted as general-VAD false alarms, and are also folded back into the pool in Section~\ref{sec:eval-cross}.

All detectors are evaluated causally on a 10\,ms grid: frame $k$ covers $[10k, 10(k{+}1))$\,ms, carries ground-truth label $y_k = 1$ if labeled speech overlaps frame $k$ by at least 5\,ms, and receives a score depending only on samples $[0, 160(k{+}1))$ (detectors with longer native hops are held via zero-order hold). ROC-AUC is the exact trapezoidal area with ties included. For $x \in \{1, 5\}$, $\tau_x$ is the highest threshold achieving miss rate $\mathrm{FN}/N_{\mathrm{pos}} \le x\%$, and $\mathrm{FA@}x\%$ is $\mathrm{FP}/N_{\mathrm{neg}}$ at $\tau_x$ (a binary detector has only its fixed operating point, reported as \texttt{N/A} when its miss exceeds $x\%$). Onset and offset lags are evaluated over all eligible transitions bordered by $\ge 200$\,ms of non-speech (128 eligible onsets and 131 eligible offsets on \texttt{dev}); an eligible onset is \emph{measured} when the preceding frame is 0 (otherwise counted as pre-triggered) and searches up to $\min(e, s + 1000\,\text{ms})$, while an eligible offset is \emph{measured} when the final speech frame is 1 (otherwise inactive) and searches up to $\min(\text{next onset}, e + 2000\,\text{ms})$. Evaluated baseline packages are \texttt{webrtcvad-wheels} 2.0.14.post1~\cite{webrtc2011}, \texttt{ten-vad} 1.0.6.10~\cite{tenvad2025}, and \texttt{silero-vad} 5.1.2 (v5) and 6.3 (v6) ONNX models~\cite{silerovad2024} on \texttt{onnxruntime} 1.32.0.

Because development iterated against \texttt{dev}, we report cumulative selection exposure directly. Across Phases~1--3, roughly 2,100 configurations were scored on \texttt{dev} (about 1,200 in Phase~1, 160 in Phase~2, 240 in Phase~2D, and 500 in Phase~3 row~29), plus roughly 500 diagnostic probe runs (300 in Phase~2D and 200 in Phase~3 row~32, where probes P1--P4 and P7 draw from \texttt{dev} audio; Section~\ref{sec:progression}). Row~34's INT8 quantization read the \texttt{dev} scoreboard once with zero tuning. Because row~32 and row~34 descend from row~29, our paired 5-fold grouped bootstrap 95\% confidence intervals on \texttt{dev} (resampled over the 54 speaker/source groups, stratified by category) are conditional on outer-fold selection and threshold fitting rather than unconditional generalization bounds. The \texttt{holdout} split stays sealed under the same SHA-256 firewall and will be unsealed once upon release freeze, evaluating both matched-miss and \texttt{dev}-transferred operating thresholds.

\subsection{Main Comparison Against Established VADs}
\label{sec:eval-main}

\begin{table*}[t]
\centering
\caption{Main comparison on the frozen \texttt{dev} split (73 headline clips, 54 speaker/source groups; 15 babble clips scored separately; \texttt{holdout} remains sealed). Core size counts the detector binary or model weights; Deployed size adds required native libraries (\texttt{libonnxruntime.so} 34,008\,KiB for Silero; \texttt{libc++}/\texttt{libc++abi}/\texttt{libunwind} 1,312\,KiB for TEN). Onset and offset lags are median milliseconds at $\tau_5$ (native decisions for WebRTC) with measured/eligible event counts in parentheses. RTF is single-threaded in the pinned Python evaluator; pure-C \texttt{bench\_rtf} is also reported for \texttt{code-vad}. Bold marks the best value among continuous-score detectors (and smallest footprint overall).}
\label{tab:main_results}
\scriptsize
\setlength{\tabcolsep}{3.6pt}
\begin{tabular}{@{}lrrrrrrrrrr@{}}
\toprule
System & Core & Deployed & FA@5\% & FA@1\% & ROC-AUC & Sing. & Babble & Onset (ms) & Offset (ms) & RTF \\
 & (KiB) & (KiB) & & & & FA@5\% & AUC & (meas./elig.) & (meas./elig.) & (Py / C) \\
\midrule
WebRTC mode~0~\cite{webrtc2011}\textsuperscript{\S} & 50.7 & 50.7 & 0.5949 & --- & 0.6910 & 0.9649 & 0.5105 & 60 (50/128) & 120 (102/131) & 0.00027 \\
WebRTC mode~1~\cite{webrtc2011}\textsuperscript{\S} & 50.7 & 50.7 & 0.5624 & --- & 0.7042 & 0.9580 & 0.5195 & 60 (60/128) & 115 (100/131) & 0.00024 \\
WebRTC mode~2~\cite{webrtc2011}\textsuperscript{\S} & 50.7 & 50.7 & --- & --- & 0.7248 & --- & 0.5378 & 60 (76/128) & 75 (90/131) & 0.00027 \\
WebRTC mode~3~\cite{webrtc2011}\textsuperscript{\S} & 50.7 & 50.7 & --- & --- & 0.7413 & --- & 0.5764 & 70 (108/128) & 40 (60/131) & 0.00024 \\
TEN VAD 10\,ms~\cite{tenvad2025} & 305.9 & 1,617.4 & 0.2508 & 0.4839 & 0.9187 & 0.8578 & 0.6287 & 80 (102/128) & 65 (98/131) & 0.01050 \\
Silero~v6 (ONNX)~\cite{silerovad2024} & 2,152.4 & 36,160.7 & 0.1348 & 0.3906 & 0.9643 & 0.5374 & 0.7184 & 80 (103/128) & 70 (103/131) & 0.00886 \\
Silero~v5 (ONNX)~\cite{silerovad2024} & 2,273.0 & 36,281.2 & 0.0887 & 0.5127 & 0.9684 & 0.2210 & \textbf{0.7790} & 90 (109/128) & 100 (112/131) & 0.01553 \\
\midrule
\textbf{\texttt{code-vad} INT8 (r34)} & \textbf{17.9} & \textbf{17.9} & \textbf{0.0777} & \textbf{0.2407} & \textbf{0.9764} & \textbf{0.0812} & 0.7239 & \textbf{70 (88/128)} & \textbf{60 (103/131)} & 0.00178 / \textbf{0.00125} \\
\bottomrule
\end{tabular}
\vspace{2pt}
\par\noindent\raggedright\scriptsize
\textsuperscript{\S}\,WebRTC outputs hard binary decisions: fixed-point (FA, miss) is $(0.5949, 2.31\%)$ in mode~0, $(0.5624, 2.92\%)$ in mode~1, $(0.4991, 5.14\%)$ in mode~2 (singing point $0.9376$), and $(0.4087, 10.87\%)$ in mode~3 (singing point $0.8516$). Baseline Python RTFs were recorded under host load (1-min loadavg $7.9\text{--}9.3$); \texttt{code-vad} \texttt{c\_rtf} was timed pinned to core~0 on default 60\,s synthetic audio.
\end{table*}

Table~\ref{tab:main_results} compares the shipped Phase~4 INT8 \texttt{code-vad} build (ledger row~34, commit \texttt{3889f2f}, merged onto \texttt{main} as \texttt{7f528ab} with identical C/table code; repository snapshot \texttt{703f860}) against WebRTC~VAD~\cite{webrtc2011} (modes~0--3), TEN~VAD~\cite{tenvad2025} (10\,ms hop), and Silero~VAD~v5 and~v6~\cite{silerovad2024} on \texttt{dev}. The stripped \texttt{code-vad} shared library occupies 17.91\,KiB (18,344\,B) with no external runtime dependencies: \textbf{0.79\%} of Silero~v5's 2,273.0\,KiB (2.22\,MiB) ONNX weight file (\textbf{0.06\%} comparing the 1.29\,KiB INT8 L4 table alone), \textbf{0.05\%} of Silero~v5's 36,281\,KiB (35.4\,MiB) deployed footprint with \texttt{libonnxruntime.so}, 17.1$\times$ smaller than TEN's core library (90.3$\times$ deployed), and 2.8$\times$ smaller than WebRTC~VAD (50.7\,KiB).

On the \texttt{dev} headline pool, \texttt{code-vad} reaches 0.0777 FA@5\%, 0.2407 FA@1\%, 0.9764 ROC-AUC, and 0.0812 singing FA@5\%. Under 5-fold grouped cross-validation (held-out thresholds, giving 0.0768 FA@5\% at 5.14\% miss, 0.2344 FA@1\% at 1.06\% miss, and 0.9764 AUC), row~34 is effectively lossless relative to the FP32 build (\texttt{4ea40e1}): $\Delta\text{FA@5} = +0.00015\;[+0.00003,\,+0.00029]$ (3/5 folds slightly higher, 2/5 tied---below our 4/5 fold-consistency regression bar, with identical global FA@5\% 0.0777 and ROC-AUC 0.9764), $\Delta\text{FA@1} = +0.0001\;[-0.0004,\,+0.0006]$, and $\Delta\text{AUC} = 0.0000$, with zero probe regressions against both Phase~1B and Phase~2 while slashing the L4 table by 61.6\% and the stripped \texttt{.so} by 32\% (8,472\,B). Against Silero~v5, the paired 95\% intervals straddle zero on FA@5\% ($\Delta\text{FA@5} = -0.0125\;[-0.0423,\,+0.0117]$, 3/5 folds) and ROC-AUC ($\Delta\text{AUC} = +0.0080\;[-0.0008,\,+0.0217]$, 3/5 folds), showing competitive performance rather than formal equivalence. At the high-recall operating point, \texttt{code-vad} shows a consistent conditional advantage, reducing Silero~v5's FA@1\% by more than half: $\Delta\text{FA@1} = -0.2625\;[-0.3289,\,-0.1932]$ across 4/5 folds. Against TEN~10\,ms, \texttt{code-vad} reduces full-\texttt{dev} FA@5\% by 0.1731 (more than 3.2$\times$), halves FA@1\% (0.4839 to 0.2407), raises ROC-AUC by $+0.0577$, cuts singing FA@5\% from 0.8578 to 0.0812, and raises babble AUC from 0.6287 to 0.7239. Earlier builds already led TEN on 4/5 folds in Phase~2C and 5/5 folds in Phase~2D ($\Delta\text{FA@5} = -0.1326\;[-0.1914,\,-0.0729]$) before Phase~3 lowered FA@5\% by another 0.043. \texttt{code-vad} also exceeds Silero~v6 on every accuracy and lag column in Table~\ref{tab:main_results}, and reduces false alarms more than $6\times$ relative to WebRTC's closest operating point (mode~2: 0.4991 FA at 5.14\% miss; mode~1: 0.5624 FA at 2.92\% miss).

Median endpoint lags at $\tau_5$ are 70\,ms onset and 60\,ms offset for \texttt{code-vad} (70\,ms and 70\,ms on native Schmitt-trigger decisions), compared with 90\,ms and 100\,ms for Silero~v5. Because lag medians condition only on non-pre-triggered onsets and active offsets, the two systems are summarized over different event subsets. Both miss zero of 128 eligible onsets, but \texttt{code-vad} pre-triggers more often (40 vs.\ 19, giving 88/128 vs.\ 109/128 measured onsets) and has more inactive utterance endings (26 inactive and 2 unreleased vs.\ 15 and 4, giving 103/131 vs.\ 112/131 measured offsets). Thus \texttt{code-vad} yields shorter measured transitions when quiet beforehand, whereas Silero~v5 holds steadier silence before speech in noisy clips; a paired common-event comparison would be needed to establish an unconditional latency advantage. Because Silero and TEN were evaluated untuned whereas \texttt{code-vad} accumulated \texttt{dev} exposure, the sealed \texttt{holdout} evaluation remains necessary to test out-of-sample generalization.

\subsection{Cross-Category Robustness and Dataset-Composition Audit}
\label{sec:eval-cross}

Pooled ROC-AUC and FA@5\% depend on the category balance of \texttt{dev}: singing and instrumental music together form 28.3\% of headline positive--negative pairs, \texttt{nonspeech} forms 33.1\% across nine sub-types (21,709 frames spanning environmental noise, clicks/impulses, coughs, keyboard typing, sneezes, applause, laughter, room tone, and silence), and \texttt{real\_world} recordings supply 51.2\% of speech frames but only 9.2\% of non-speech frames. Tables~\ref{tab:reagg} and~\ref{tab:cross_auc} break down \texttt{code-vad} (using the row~32 FP32 L4 table; row~34 INT8 quantization shifts frame probabilities on a 23\,s synthetic clip by a mean $|\Delta p|$ of $6.4\times 10^{-5}$, max $2.1\times 10^{-3}$, matches the audited full-\texttt{dev} slices of the FP32 build \texttt{b15aabb} within $0.0002$---\texttt{real\_world} AUC 0.8498 vs.\ 0.8496, FA@5\% 0.4058 vs.\ 0.4056; singing FA@5\% 0.0812 vs.\ 0.0812; instrumental 0.0040 vs.\ 0.0039; laughter 0.0951 vs.\ 0.0951---and nudges babble AUC $+0.0002$ from 0.7237 to 0.7239, with 10\,dB moving from 0.8338 to 0.8341), Silero~v5, and TEN across six pools, weightings, and all 18 positive-by-negative category cells.

\begin{table}[t]
\centering
\caption{Re-aggregated \texttt{dev} metrics across category exclusions, equal-category weighting, and hard slices (\texttt{code-vad} evaluated on the row~32 FP32 table; row~34 INT8 matches audited headline/slice metrics within $0.0002$ and babble 10\,dB $+0.0003$). Babble AUC is broken down by SNR (10 / 5 / 0\,dB).}
\label{tab:reagg}
\scriptsize
\setlength{\tabcolsep}{3.5pt}
\begin{tabular}{@{}llrrr@{}}
\toprule
Regime & Metric & \texttt{code-vad} & Silero~v5 & TEN \\
\midrule
\multirow{3}{*}{Standard headline} & AUC & \textbf{0.9764} & 0.9684 & 0.9187 \\
 & FA@5\% & \textbf{0.0777} & 0.0887 & 0.2508 \\
 & FA@1\% & \textbf{0.2405} & 0.5127 & 0.4839 \\
\midrule
\multirow{3}{*}{Without singing} & AUC & 0.9766 & \textbf{0.9771} & 0.9666 \\
 & FA@5\% & 0.0771 & \textbf{0.0660} & 0.1469 \\
 & FA@1\% & \textbf{0.2526} & 0.4780 & 0.4061 \\
\midrule
\multirow{3}{*}{With babble included} & AUC & 0.9451 & \textbf{0.9459} & 0.8903 \\
 & FA@5\% & 0.1821 & \textbf{0.1779} & 0.3277 \\
 & FA@1\% & \textbf{0.3259} & 0.4626 & 0.5284 \\
\midrule
\multirow{3}{*}{Equal-cat.\ ($3\times 6$)} & AUC & \textbf{0.9691} & 0.9608 & 0.9105 \\
 & FA@5\% & \textbf{0.0996} & 0.1042 & 0.2603 \\
 & FA@1\% & \textbf{0.2677} & 0.6170 & 0.5119 \\
\midrule
\multirow{3}{*}{\texttt{real\_world} only} & AUC & 0.8498 & \textbf{0.9016} & 0.8946 \\
 & FA@5\% & 0.4411 & \textbf{0.2983} & 0.3678 \\
 & FA@1\% & 0.6865 & \textbf{0.5682} & 0.6511 \\
\midrule
\multirow{3}{*}{Babble AUC} & 10\,dB & 0.8338 & \textbf{0.9220} & 0.7341 \\
 & 5\,dB & 0.7213 & \textbf{0.7968} & 0.6674 \\
 & 0\,dB & 0.6314 & \textbf{0.6344} & 0.4845 \\
\bottomrule
\end{tabular}
\end{table}

\begin{table*}[t]
\centering
\caption{Pairwise positive-by-negative ROC-AUC on the \texttt{dev} headline pool ($3.85\times 10^9$ pairs), showing \texttt{code-vad} (row~32 FP32 table) AUC, the difference $\Delta = \text{\texttt{code-vad}} - \text{Silero~v5}$ in parentheses, and each cell's percentage share of all headline pairs. Row and column headers give marginal pair shares.}
\label{tab:cross_auc}
\scriptsize
\setlength{\tabcolsep}{4.2pt}
\begin{tabular}{@{}lrrrrrr@{}}
\toprule
Positive $\backslash$ Negative & \texttt{clean\_speech} & \texttt{steady\_noise} & \texttt{real\_world} & \texttt{singing} & \texttt{instrumental} & \texttt{nonspeech} \\
(row pair share) & (10.80\%) & (18.60\%) & (9.19\%) & (14.61\%) & (13.71\%) & (33.08\%) \\
\midrule
\texttt{clean\_speech} & 0.9930 ($+0.0058$) & 0.9903 ($+0.0094$) & 0.9021 ($+0.0002$) & 0.9824 ($+0.0669$) & 0.9994 ($+0.0164$) & 0.9964 ($+0.0132$) \\
(17.06\%) & \textit{1.84\%} & \textit{3.17\%} & \textit{1.57\%} & \textit{2.49\%} & \textit{2.34\%} & \textit{5.65\%} \\
\addlinespace[2pt]
\texttt{steady\_noise} & 0.9865 ($-0.0023$) & 0.9830 ($-0.0000$) & 0.8699 ($-0.0404$) & 0.9762 ($+0.0538$) & 0.9985 ($+0.0144$) & 0.9926 ($+0.0081$) \\
(31.78\%) & \textit{3.43\%} & \textit{5.91\%} & \textit{2.92\%} & \textit{4.64\%} & \textit{4.36\%} & \textit{10.51\%} \\
\addlinespace[2pt]
\texttt{real\_world} & 0.9852 ($-0.0049$) & 0.9763 ($-0.0083$) & 0.8498 ($-0.0518$) & 0.9726 ($+0.0567$) & 0.9983 ($+0.0093$) & 0.9916 ($+0.0040$) \\
(51.15\%) & \textit{5.53\%} & \textit{9.52\%} & \textit{4.70\%} & \textit{7.47\%} & \textit{7.02\%} & \textit{16.92\%} \\
\bottomrule
\end{tabular}
\end{table*}

Tables~\ref{tab:reagg} and~\ref{tab:cross_auc} show how sensitive the headline comparison is to category composition. Removing singing flips both AUC (0.9766 vs.\ 0.9771) and FA@5\% (0.0771 vs.\ 0.0660) slightly in favor of Silero~v5, while \texttt{code-vad} retains its FA@1\% advantage (0.2526 vs.\ 0.4780) and continues to lead TEN ($+0.0100$ AUC, $-0.0698$ FA@5\%). Folding all 15 babble clips into the headline pool gives a similar result: Silero~v5 leads slightly on AUC (0.9459 vs.\ 0.9451) and FA@5\% (0.1779 vs.\ 0.1821), while \texttt{code-vad} stays lower on FA@1\% (0.3259 vs.\ 0.4626). Equal-category weighting across all $3\times 6$ cells favors \texttt{code-vad} on all three metrics (0.9691 vs.\ 0.9608 AUC, 0.0996 vs.\ 0.1042 FA@5\%, 0.2677 vs.\ 0.6170 FA@1\%); collapsing singing and instrumental into one music bucket ($3\times 5$) gives 0.9653 vs.\ 0.9624 AUC, 0.1120 vs.\ 0.1034 FA@5\%, and 0.3027 vs.\ 0.5964 FA@1\%. In Table~\ref{tab:cross_auc}, \texttt{code-vad} leads Silero~v5 in every cell of the \texttt{singing} ($+0.0538$ to $+0.0669$), \texttt{instrumental} ($+0.0093$ to $+0.0164$), and \texttt{nonspeech} ($+0.0040$ to $+0.0132$) columns, which account for 61.4\% of headline pairs.

On the other hand, both neural baselines clearly outperform \texttt{code-vad} on \texttt{real\_world} recordings (9.19\% of headline pairs; 4.70\% within-\texttt{real\_world}), where \texttt{code-vad} reaches 0.8498 AUC, 0.4411 local FA@5\% (0.4058 at headline $\tau_5$), and 0.6865 FA@1\%, behind both Silero~v5 (0.9016 / 0.2983 / 0.5682) and TEN (0.8946 / 0.3678 / 0.6511). Across the 12 \texttt{real\_world} clips, \texttt{code-vad} trails Silero~v5 on 11 clips, with the largest deficits on \texttt{dev\_real\_world\_001} (0.7774 vs.\ 0.9863, $-0.2089$) and \texttt{dev\_real\_world\_002} (0.8620 vs.\ 0.9768, $-0.1148$), where non-stationary background clutter fills short speech pauses. On multi-talker babble, Silero~v5 leads at 10\,dB (0.9220 vs.\ 0.8338 AUC) and 5\,dB (0.7968 vs.\ 0.7213), both converge at 0\,dB (0.6344 vs.\ 0.6314), and \texttt{code-vad} leads TEN at all three SNRs.

We also measure probability calibration on the headline pool (row~32 FP32 table). \texttt{code-vad} records a Brier score of 0.0853 (0.1570 on positives, 0.0212 on negatives), negative log-likelihood (NLL) 0.2853, and 10-bin expected calibration error (ECE) 0.1035, compared with 0.0558 Brier (0.0596 pos / 0.0524 neg), 0.2700 NLL, and 0.0391 ECE for Silero~v5 (and 0.1196 Brier, 0.4106 NLL, 0.1116 ECE for TEN). Consistent with Section~\ref{sec:arch-l5}, multiplying $\sigma(L_t)$ by $a_t$ under frame discounting keeps speech scores well below~1 (median 0.8754 vs.\ 0.9984 for Silero~v5 and 0.9270 for TEN), inflating positive Brier error and ECE. Note that raw score quantiles (such as the 95th-percentile negative score of 0.1663 vs.\ 0.7075 for Silero~v5) reflect score scaling rather than ROC ranking, since monotonic transforms change quantiles without altering FA@1\%; \texttt{code-vad}'s lower FA@1\% instead reflects fewer hard-negative frames outranking the lowest-scoring 1\% of speech frames.

\subsection{External-Validation Geometry, Capacity, and Factorization Ablation}
\label{sec:eval-extval}

To separate the contributions of classifier geometry, projection dimension, class priors, L5 temporal factorization, and nonlinear capacity without \texttt{dev} frames, we evaluate controlled FP32 fold-refit variants on 3-fold grouped \texttt{EXT-VAL} (2,244 clips, 2.98M frames). Every variant runs on the same 32 frozen cues and identical \texttt{active} and L5 code unless explicitly bypassed. Figure~\ref{fig:geometry_ablation} plots matched-miss FA@5\% (\texttt{eq5}, evaluated at exact 5.00\% miss) across LDA dimensions $d \in \{2, 4, 6, 8\}$, and Table~\ref{tab:extval_ablation} reports the full suite.

\input{figures/fig_geometry_ablation}

\begin{table*}[t]
\centering
\caption{Controlled 3-fold grouped \texttt{EXT-VAL} ablation (2,244 clips, 2.98M frames; FP32 fold refits) on the same 32 frozen cues with fold-isolated \texttt{MIX} denominators and tie-averaged mid-rank ROC-AUC. \texttt{eq5} is FA at exact 5.00\% miss; \texttt{FA@1\%} uses fold-transferred $\tau_1$ (realized miss $1.00\text{--}1.39\%$, with \texttt{mlp\_32cues} at $1.39\%$ vs.\ $1.09\%$ for \texttt{full\_nd8}). \texttt{Rel.} is mean release time after speech in ms; \texttt{Whisp.\ Rec.} is whisper recall at $\tau_5$.}
\label{tab:extval_ablation}
\scriptsize
\setlength{\tabcolsep}{3.5pt}
\begin{tabular}{@{}llrrrrrrrrr@{}}
\toprule
Variant & Family / Change & Params & \texttt{eq5} & FA@1\% & ROC-AUC & Sing. & Laugh & Rel. & Whisp. & Babble \\
 & & (Tot./Kind) & (5\% miss) & & & FA@5 & FA@5 & (ms) & Rec. & AUC \\
\midrule
\texttt{binary\_lda} & 2-class Fisher LDA & 98 / 26 & 0.2490 & 0.5845 & 0.9441 & 0.407 & 0.383 & 144.3 & 0.501 & 0.7451 \\
\texttt{spherical\_nd8} & 13-cl.\ $\alpha{=}0$, $d{=}8$ & 389 / 317 & 0.1743 & 0.4771 & 0.9616 & 0.178 & 0.211 & 143.9 & 0.314 & 0.7288 \\
\texttt{diag\_nd8} & 13-cl.\ diag $\alpha{=}0.5$, $d{=}8$ & 493 / 421 & 0.1698 & 0.4916 & 0.9639 & 0.133 & 0.204 & 153.2 & 0.334 & 0.7280 \\
\textbf{\texttt{full\_nd8} (FP32 arch.)} & 13-cl.\ full QDA $\alpha{=}0.5$, $d{=}8$ & 857 / 785 & 0.1460 & 0.4228 & 0.9681 & 0.108 & 0.189 & 136.1 & 0.336 & 0.7319 \\
\texttt{full\_nd8\_a1} & Unshrunk QDA ($\alpha{=}1.0$) & 857 / 785 & 0.1383 & 0.4206 & 0.9700 & 0.061 & 0.179 & 134.2 & 0.524 & 0.7262 \\
\texttt{full\_nd8\_uniform\_prior} & Uniform $1/13$ prior & 857 / 785 & 0.1608 & 0.4629 & 0.9655 & 0.095 & 0.280 & 131.5 & 0.819 & 0.7354 \\
\midrule
\texttt{bypass\_no\_hmm} & No HMM: $\sigma(\ell_{\text{kind}})\sigma(\ell_{\text{act}})$ & 857 / 785 & 0.2032 & 0.4266 & 0.9624 & 0.209 & 0.385 & 145.6 & 0.790 & 0.7244 \\
\texttt{bypass\_no\_active} & No active ($a_t{=}1$ in HMM) & 857 / 785 & 0.3363 & 0.6079 & 0.9422 & 0.119 & 0.322 & 299.0 & 0.247 & 0.7204 \\
\texttt{bypass\_no\_kind} & No kind ($\sigma(\ell_{\text{act}})$ only) & 857 / 785 & 0.6216 & 0.8313 & 0.8159 & 0.909 & 0.690 & 94.7 & 0.960 & 0.7121 \\
\texttt{bypass\_no\_kind\_hmm} & No kind ($\tilde{k}_t{=}0$ in HMM) & 857 / 785 & 0.5612 & 0.8049 & 0.8292 & 0.910 & 0.674 & 94.8 & 0.961 & \textbf{0.7923} \\
\texttt{bypass\_no\_fresh} & No novelty (\texttt{FRESH\_BONUS}${=}0$) & 857 / 785 & 0.1431 & 0.3809 & 0.9691 & 0.115 & 0.213 & 123.3 & 0.367 & 0.7394 \\
\midrule
\texttt{mlp\_32cues} & 25$\to$64 ReLU$\to$1 MLP & 1,801 / 1,729 & \textbf{0.1121} & \textbf{0.2813} & \textbf{0.9742} & \textbf{0.058} & \textbf{0.138} & \textbf{111.9} & 0.690 & 0.7324 \\
\bottomrule
\end{tabular}
\end{table*}

\paragraph{Multi-modal Gaussians vs.\ binary hyperplane.}
On \texttt{EXT-VAL}, a single binary Fisher hyperplane~\cite{fisher1936use} (\texttt{binary\_lda}, 98 parameters) reaches 0.2490 \texttt{eq5} and 0.9441 AUC. Replacing that binary model with 13 spherical unit-covariance Gaussians in an 8D LDA subspace (\texttt{spherical\_nd8}, 389 parameters) drops \texttt{eq5} to 0.1743 ($-0.0747$), cutting singing FA@5\% from 0.407 to 0.178 and laughter FA@5\% from 0.383 to 0.211. Adding regularized full class covariances~\cite{friedman1989regularized} (\texttt{full\_nd8}, $\alpha=0.5$, 857 parameters, the FP32 architecture quantized in row~34) lowers \texttt{eq5} further to 0.1460 ($-0.1030$ total). Moving from binary LDA to 13 spherical Gaussians (which changes subspace dimension, class count, log-sum-exp mixture scoring, and class priors together) accounts for 72.5\% of the total drop to full QDA, while per-class covariance contributes the remaining 27.5\% ($-0.0283$). Diagonal covariance (\texttt{diag\_nd8}, 493 parameters, 0.1698 \texttt{eq5}) adds only $-0.0045$ beyond spherical, showing that off-diagonal correlations within each class matter far more than axis-aligned variance scaling. Across dimensions (Fig.~\ref{fig:geometry_ablation}), the largest drop occurs from $d=2$ to $d=4$ (0.2361 to 0.1659 for full QDA), with steady gains through $d=8$.

\paragraph{Shrinkage and class priors.}
Removing covariance shrinkage (\texttt{full\_nd8\_a1}, $\alpha=1.0$, where every fold's class covariance remained positive definite with $\lambda_{\min} \ge 0.0225$) lowers \texttt{EXT-VAL} \texttt{eq5} to 0.1383 (singing FA 0.061, music 0.023) and raises whisper recall from 0.336 to 0.524, while raising whisper-pause FA (0.161 vs.\ 0.099); we keep $\alpha=0.5$ to limit covariance variance on unseen domains. Replacing the training-share priors in \texttt{offset[]} with a uniform $1/13$ prior (\texttt{full\_nd8\_uniform\_prior}) raises \texttt{eq5} by $+0.0148$ (0.1608, with laughter FA rising from 0.189 to 0.280 and whisper-pause FA from 0.099 to 0.217) while lifting whisper recall from 0.336 to 0.819. Because uniform priors shift all 13 class offsets simultaneously, isolating the whisper prior alone would require a single-class offset sweep, though the jump confirms strong prior sensitivity for whisper.

\paragraph{L5 temporal factorization.}
The L5 bypass ablations quantify each branch's role. Bypassing the forward HMM (\texttt{bypass\_no\_hmm}) raises \texttt{eq5} from 0.1460 to 0.2032 ($+0.0572$) and roughly doubles singing (0.108 to 0.209) and laughter (0.189 to 0.385) false alarms while nearly tripling music FA (0.055 to 0.142). Removing the fast \texttt{active} branch (\texttt{bypass\_no\_active}) raises \texttt{eq5} to 0.3363, pushes clean-speech pause FA from 0.166 to 0.766, and more than doubles mean release time from 136.1\,ms to 299.0\,ms. Removing the slow \texttt{kind} classifier (\texttt{bypass\_no\_kind}) collapses \texttt{eq5} to 0.6216 (0.8159 AUC, singing and music FA 0.909); keeping the HMM cold-start prior ramp with $\tilde{k}_t=0$ (\texttt{bypass\_no\_kind\_hmm}) yields 0.5612 \texttt{eq5}, but reaches 0.7923 babble AUC. Disabling the novelty bonus (\texttt{bypass\_no\_fresh}) gives a mixed trade-off: on pooled \texttt{EXT-VAL} it lowers \texttt{eq5} slightly (0.1431), cuts FA@1\% from 0.4228 to 0.3809, lowers FA@5\% on noisy-speech pauses (0.261 to 0.228) and dialogue pauses (0.297 to 0.236), and trims release time to 123.3\,ms, but raises FA@5\% on steady noise (0.013 to 0.019), impulses (0.020 to 0.037), and noise steps (0.006 to 0.014); we retain it in L5 for cold-start and post-silence onset probes.

\paragraph{Nonlinear MLP benchmark and babble.}
To test how much headroom remains in the \texttt{kind} scorer on the same features, we trained a single-hidden-layer 64-ReLU MLP (\texttt{mlp\_32cues}) taking the 25 \texttt{kind} cues as input (1,729 MLP parameters plus 72 shared standardization and active parameters = 1,801 total; Adam with cosine decay over 12 epochs, 29.3\,s across 3 folds) with identical \texttt{active} and L5 stages. This compact MLP lowers \texttt{eq5} by 23.2\% relative to \texttt{full\_nd8} (0.1460 to 0.1121), cuts FA@1\% to 0.2813 (at 1.39\% realized miss vs.\ 1.09\% for \texttt{full\_nd8}), lowers singing FA to 0.058, music FA to 0.019, and dialogue-pause FA from 0.297 to 0.165, raises AUC to 0.9742, and lifts whisper recall to 0.690. On multi-talker babble, however, the MLP scores 0.7324 AUC against 0.7319 for \texttt{full\_nd8}. That flat delta does not by itself prove babble is bounded solely by the 32 cues: \texttt{fit.py} excludes babble from its 13 \texttt{kind} classes (while including babble clips in the 7-cue \texttt{active} fit), so neither QDA nor the MLP's kind training weights see babble labels, and both \texttt{binary\_lda} (0.7451) and \texttt{bypass\_no\_kind\_hmm} (0.7923) achieve higher babble AUC on subsets of the same cues. Thus the babble deficit is consistent with both missing foreground-attribution cues and a mismatch between the non-babble \texttt{kind} objective and overlapping talkers.

\subsection{Footprint and Real-Time Complexity}
\label{sec:eval-complexity}

The stripped release library \texttt{libcode\_vad.stripped.so} occupies 17.91\,KiB (18,344\,B), built from 13.04\,KiB (13,356\,B) of \texttt{.text+.rodata} in \texttt{libcode\_vad.a} using \texttt{-O2} on \texttt{L0}--\texttt{L2} and \texttt{L4}, \texttt{-Os} elsewhere, \texttt{-fno-asynchronous-unwind-tables}, a symbol version script exporting only \texttt{code\_vad\_*}, and \texttt{-z noseparate-code} while retaining RELRO (Table~\ref{tab:provenance}). The INT8-quantized L4 parameter table accounts for 1.29\,KiB (1,316\,B: 772 \texttt{int8} entries plus 136 floats, 61.6\% smaller than FP32). The library links only against \texttt{libm}, holds all per-stream state inside a caller-allocated 10,720\,B (10.47\,KiB) flat buffer, and performs zero heap allocations inside \texttt{code\_vad\_push\_frame}. Static code plus per-instance state totals 23.51\,KiB (stripped shared object plus state totals 28.38\,KiB, excluding stack temporaries).

Each 10\,ms frame runs two 512-point real FFTs (STFT analysis and whitened autocorrelation), an 8-harmonic phase-vocoder refinement on voiced frames, a 20-band minimum-statistics update, the L4 scorer, and the 2-state HMM step. Inside L4, the matrix-vector core executes 668 multiply-adds per frame (200 for the $25\times 8$ LDA projection and 468 for the 13 lower-triangular matrix-vector products $\mathbf{U}_c(\mathbf{y} - \boldsymbol{\mu}_c)$), alongside 32 standardizations/clips, on-the-fly scale dequantization, 104 squared-norm accumulations, 7 active-discriminant multiply-adds, and 13 \texttt{expf}/\texttt{logf} evaluations. With only 668 L4 MACs per frame, parameter evaluation is lightweight alongside the two 512-point FFTs and pitch search. Benchmarked with \texttt{bench\_rtf} pinned to core~0 (\texttt{taskset -c 0}) of an AMD Ryzen~5 PRO~3400G (1-min loadavg 1.13, median of 21 passes over the default 60\,s synthetic PCM16 stream), the pure-C frame loop runs at \texttt{c\_rtf} $= 0.001248$, or 12.5\,$\mu$s per 10\,ms frame (about 801$\times$ real-time, 0.12\% of one CPU core). Inside the pinned Python evaluator on \texttt{dev}, \texttt{code-vad} runs at 0.00178 RTF versus 0.01553 for Silero~v5 (8.7$\times$ faster), 0.00886 for Silero~v6 (5.0$\times$ faster), and 0.01050 for TEN (5.9$\times$ faster); because the Python baseline runs occurred under host load (1-min loadavg 7.9--9.3), those Python ratios are indicative rather than controlled idle-core speedups.

%% file: figures/fig_geometry_ablation.tex
\begin{figure}[t]
\centering
\begin{tikzpicture}
\begin{axis}[
  width=\columnwidth,
  height=5.9cm,
  xmin=1.55, xmax=8.60,
  ymin=0.098, ymax=0.272,
  xtick={2, 4, 6, 8},
  xticklabels={$2$, $4$, $6$, $8$},
  ytick={0.10, 0.12, 0.14, 0.16, 0.18, 0.20, 0.22, 0.24, 0.26},
  yticklabels={0.10, 0.12, 0.14, 0.16, 0.18, 0.20, 0.22, 0.24, 0.26},
  xlabel={LDA projection dimension $d$},
  ylabel={Matched-miss FA@5\% (\texttt{eq5})},
  grid=major,
  major grid style={gray!18, line width=0.35pt},
  tick label style={font=\scriptsize},
  label style={font=\footnotesize},
  legend style={
    font=\scriptsize,
    at={(0.98,0.82)},
    anchor=north east,
    fill=white,
    fill opacity=0.94,
    draw=gray!45,
    cells={anchor=west},
    inner sep=2.5pt,
  },
  clip=true,
]
  \addplot[
    color=gray!65!black,
    dashed,
    line width=0.85pt,
    forget plot,
  ] coordinates {
    (1.55, 0.2490)
    (8.60, 0.2490)
  };
  \node[font=\scriptsize, text=gray!45!black, anchor=south east, inner sep=1.5pt]
    at (axis cs:8.48, 0.2505) {Binary Fisher LDA: $0.2490$ (98 params)};

  \addplot[
    color=red!70!black,
    densely dotted,
    line width=0.95pt,
    forget plot,
  ] coordinates {
    (1.55, 0.1121)
    (8.60, 0.1121)
  };
  \node[font=\scriptsize, text=red!70!black, anchor=south east, inner sep=1.5pt]
    at (axis cs:8.48, 0.1135) {64-ReLU MLP (25 kind cues): $0.1121$ (1,801 tot.)};

  \addplot[
    color=orange!80!black,
    solid,
    line width=1.0pt,
    mark=triangle*,
    mark size=2.5pt,
    mark options={fill=orange!80!black},
  ] coordinates {
    (2, 0.2488)
    (4, 0.1880)
    (6, 0.1851)
    (8, 0.1743)
  };
  \addlegendentry{13-class Spherical ($\alpha=0$)}

  \addplot[
    color=teal!75!black,
    solid,
    line width=1.0pt,
    mark=square*,
    mark size=2.1pt,
    mark options={fill=teal!75!black},
  ] coordinates {
    (2, 0.2502)
    (4, 0.1830)
    (6, 0.1824)
    (8, 0.1698)
  };
  \addlegendentry{13-class Diagonal ($\alpha=0.5$)}

  \addplot[
    color=blue!72!black,
    solid,
    line width=1.2pt,
    mark=*,
    mark size=2.4pt,
    mark options={fill=blue!72!black},
  ] coordinates {
    (2, 0.2361)
    (4, 0.1659)
    (6, 0.1575)
    (8, 0.1460)
  };
  \addlegendentry{13-class Full QDA ($\alpha=0.5$)}

  \node[font=\scriptsize, text=orange!75!black, anchor=south east, xshift=-1pt, yshift=3pt, inner sep=1pt]
    at (axis cs:8, 0.1743) {$0.1743$};
  \node[font=\scriptsize, text=teal!70!black, anchor=north east, xshift=-1pt, yshift=-3pt, inner sep=1pt]
    at (axis cs:8, 0.1698) {$0.1698$};
  \node[font=\scriptsize\bfseries, text=blue!72!black, anchor=north east, xshift=-1pt, yshift=-4pt, inner sep=1pt]
    at (axis cs:8, 0.1460) {$0.1460$ (FP32 arch., 857 params)};
\end{axis}
\end{tikzpicture}
\caption{Matched-miss false-alarm rate at exactly 5.00\% miss (\texttt{eq5}) on 3-fold speaker/source-grouped \texttt{EXT-VAL} (2,244 clips, 2.98M frames; FP32 fold refits) as a function of LDA subspace dimension $d \in \{2,4,6,8\}$ for three 13-class Gaussian families on the same 32 cues. Horizontal reference lines mark the binary Fisher LDA baseline (98 parameters) and a 1-hidden-layer 64-ReLU MLP on the 25 kind cues (1,801 total parameters). Moving from binary LDA to 13 spherical Gaussians in 8D (\texttt{spherical\_nd8}) accounts for 72.5\% of the drop to the 13-class full QDA architecture quantized in row~34.}
\label{fig:geometry_ablation}
\end{figure}
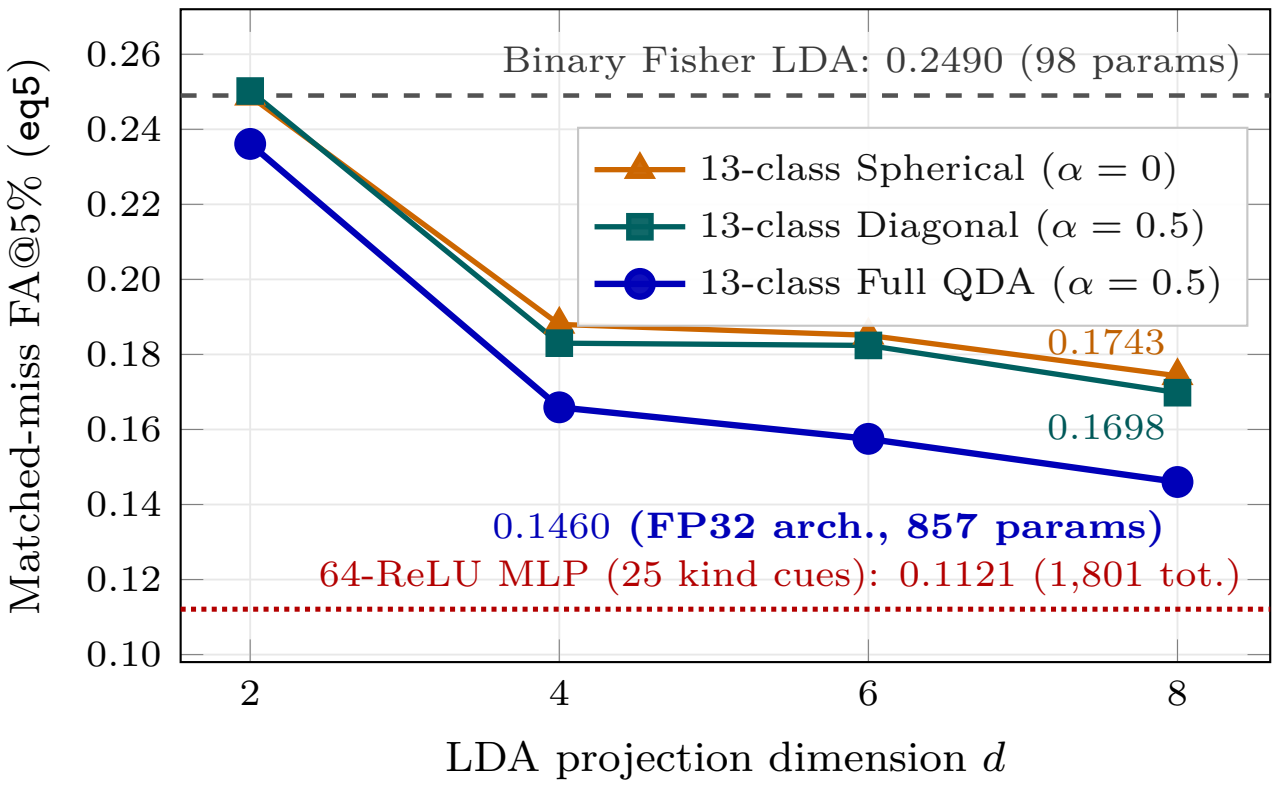

%% file: sections/06_explainability.tex
\section{Mechanistic Analysis and Limitations}
\label{sec:explainability}

Because \texttt{code-vad} consists of 1,532~lines of C99 and an analytically solved 1.29\,KiB INT8 Gaussian table, every feature has physical units, the frame scorer is a closed-form statistical function, and edge-case misclassifications can be tested directly by cue substitution.
This section separates physical invariants from fitted parameters, analyzes the 13-class geometry in the 8D LDA subspace and the Row~33 synthetic-voice cue-substitution experiment (both evaluated on the row~32 FP32 L4 table, whose INT8 quantization in row~34 shifts frame probabilities on a 23\,s synthetic clip by a mean $|\Delta p|$ of $6.4\times 10^{-5}$, max $2.1\times 10^{-3}$), and summarizes open failure modes and engineering limitations.

\subsection{What Is Physically Specified vs.\ Statistically Fitted}
\label{sec:phys-vs-stat}

Across \texttt{L0}--\texttt{L6} (Table~\ref{tab:provenance}), the codebase separates acoustic structure from statistical estimation:
\begin{itemize}[leftmargin=1.3em,itemsep=2pt,topsep=3pt]
\item \textbf{L0--L3 (acoustic measurements and adaptive state, 0 fitted weights).} Gain invariance down to about $-55$\,dBFS comes from the $-40$\,dB spectral floor~(\ref{eq:rel-floor}), local whitening, $-30$\,dB relative cepstral flooring, and differential dB cues in \texttt{activity.c}. Harmonic coherence uses the $h^2$-weighted 8-harmonic phase vocoder~(\ref{eq:pv-weight})--(\ref{eq:misfit}), and broadband step rejection uses the convex Jensen gap~(\ref{eq:rise-ev})--(\ref{eq:am-gm}), which vanishes for uniform band rises ($G = 0$) and lifts the floor up to $+10$\,dB per 200\,ms trigger when mean log rise exceeds $\ln 2$ (3\,dB; requiring two lifts for a $+20$\,dB step and three for $+30$\,dB).
\item \textbf{L4 (closed-form statistical table, 1.29\,KiB INT8).} All fitted weights reside in \texttt{src/l4/scorer.c} (857 closed-form Gaussian parameters stored as 772 \texttt{int8} entries plus 136 floats including 51 quantization scales) and are solved analytically by \texttt{fit.py} on \texttt{vad-train-ext} without gradient descent (Section~\ref{sec:arch-l4}).
\item \textbf{L5 (empirically tuned temporal filter, 13 scalars).} The two-state forward HMM in \texttt{src/l5/temporal.c} combines 11 tuned temporal constants with two decision hysteresis thresholds ($\mathrm{ON}=0.0675$, $\mathrm{OFF}=0.061$) applied to the smoothed ABI output score $s_t$~(\ref{eq:smooth})--(\ref{eq:hyst}).
\end{itemize}

Inspecting the 857 fitted parameters (on the row~32 FP32 table) exposes two statistical properties directly. First, in the 7-cue activity discriminant \texttt{cv\_active}, the mid-band SNR weight \texttt{snr\_middle} is negative ($-0.835$ per standard deviation), opposing \texttt{active\_evidence} ($+1.038$), \texttt{top60} ($+0.884$), \texttt{mean120} ($+0.783$), and \texttt{snr\_low} ($+0.386$). Because mid-band SNR is strongly collinear with broadband speech evidence, it acts as a suppressor variable rather than an independent monotonic speech cue. Second, the smoothed ABI output $s_t$ is an uncalibrated decision score rather than a calibrated posterior probability: its hysteresis thresholds sit near $0.0675/0.061$ and its headline calibration error ($\mathrm{ECE}=0.1035$, Brier $0.0853$) is higher than Silero~v5's ($\mathrm{ECE}=0.0391$, Brier $0.0558$), even though $s_t$ ranks frames slightly higher overall ($\mathrm{AUC}=0.9764$ vs.\ $0.9684$).

\subsection{Classifier Geometry in the 8D LDA Subspace}
\label{sec:lda-geometry}

On the 36-cue Phase~3 setup (row~29), a single linear hyperplane reached $0.1398$ full-\texttt{dev} FA@5\%, whereas 13 regularized Gaussians in an 8D Fisher subspace cut FA@5\% by 40\% to $0.0836$ (and subsequent 32-cue LOO trimming reached $0.0777$ on \texttt{dev}; on controlled 32-cue \texttt{EXT-VAL}, binary LDA vs.\ 13-class full QDA moves \texttt{eq5} from $0.2490$ to $0.1460$). Inspecting the row~32 FP32 matrices \texttt{axis[25][8]}, \texttt{centre[13][8]}, and \texttt{whiten[13][36]} explains where that gain comes from.

\input{figures/fig_lda_map}

The eight LDA axes align with interpretable acoustic dimensions. Axis~0 measures articulated spectral and pitch motion, loaded mainly on \texttt{mean\_flux} ($-0.681$), \texttt{glide} ($-0.469$), \texttt{fit} ($-0.399$), \texttt{dev\_flux} ($+0.351$), and \texttt{speed\_ctx} ($-0.347$). All six talking centers lie on its negative half ($-1.32$ to $-0.30$), whereas sustained non-talking sounds sit far positive (\texttt{singing} $+1.64$, \texttt{music} $+2.99$, \texttt{hum} $+4.04$). Axis~1 measures voicing, loaded on \texttt{mean\_voicing} ($-0.589$), \texttt{glide} ($-0.509$), \texttt{mean\_flux} ($+0.459$), \texttt{misfit\_in} ($+0.324$), and \texttt{speed\_ctx} ($-0.322$). It separates strongly harmonic sources (\texttt{singing} $-2.14$, \texttt{flat} $-1.22$, \texttt{speech\_clean} $-1.02$, \texttt{hum} $-0.90$) from unvoiced and impulsive sounds (\texttt{whisper} $+1.95$, \texttt{noise\_steady} $+1.67$, \texttt{impulse} $+2.18$, \texttt{noise\_step} $+2.66$). Axes~2--7 capture flux dispersion (\texttt{dev\_flux} $-0.825$, \texttt{fit} $+0.482$ on Axis~2), harmonic phase coherence (\texttt{misfit\_in} $-0.878$ on Axis~3), evidence-versus-SNR contrast (Axes~4 and~7), and syllabic envelope dynamics (\texttt{depth\_spread} $+0.911$, \texttt{depth} $-0.634/+0.510$, \texttt{duty} $-0.503$ on Axes~5--6).

Figure~\ref{fig:lda_map} projects all 13 class centers onto Axes~0 and~1. Although the 13 point centers are linearly separable in the full 8D subspace (for instance, on the FP32 table, $y_0 + 0.5 y_5 = 0$ places every talking center below $-0.21$ and every non-talking center above $+0.04$; on the row~34 INT8 table, the bounds shift by $<0.01$ to $-0.208$ and $+0.034$), the talking classes span both extremes of the voicing axis and sit close to opposite-group distributions. In 8D Euclidean distance, \texttt{whisper} ($-0.30,+1.95$ on Axes~0--1) lies closer to three non-talking centers (\texttt{laughter\_nonspeech} $1.99$, \texttt{noise\_steady} $2.02$, \texttt{impulse} $2.23$) than to any talking center (\texttt{speech\_reverb} $2.51$, \texttt{speech\_noisy} $2.68$, \texttt{dialogue} $3.16$, \texttt{speech\_clean} $3.20$, \texttt{flat} $3.61$). At the voiced pole, \texttt{flat} ($-0.58,-1.22$) borders \texttt{singing} ($+1.64,-2.14$, distance $3.26$). This proximity does not mean linear models fail specifically on whisper: \texttt{binary\_lda} achieves higher whisper recall ($0.501$) than 13-class QDA ($0.336$; Table~\ref{tab:extval_ablation}), and Phase~2D's linear head reached $0.1197$ nested-CV FA@5\%. Empirically, however, fitting a single binary hyperplane leaves substantially higher overlap across these multi-modal poles (\texttt{binary\_lda} $0.2490$ \texttt{EXT-VAL} \texttt{eq5} vs.\ $0.1743$ for 13 spherical Gaussians and $0.1460$ for 13-class full QDA).

Per-class precision factors \texttt{whiten[13][36]} ($\mathbf{U}_c$) refine those multi-modal boundaries. Across the six talking classes, $\mathbf{U}_c$ stays close to diagonal, with off-diagonal-to-diagonal Frobenius ratios from $0.102$ (\texttt{flat}) to $0.152$ (\texttt{speech\_reverb}), whereas five non-talking classes show stronger cross-axis coupling: \texttt{noise\_step} ($0.172$), \texttt{singing} ($0.184$), \texttt{music} ($0.199$), \texttt{impulse} ($0.205$), and \texttt{hum} ($0.374$). In precision scale, the stationary and step noise classes are the tightest overall (\texttt{noise\_steady} mean diagonal $1.12$, $\ln|\mathbf{U}_c|=+0.88$; \texttt{noise\_step} $1.19$, $\ln|\mathbf{U}_c|=+1.36$), slightly tighter than the six talking classes ($1.05$--$1.09$, $\ln|\mathbf{U}_c|\in[+0.37,+0.70]$), while the tonal and transient distractors are wider (\texttt{music} $0.83$, $\ln|\mathbf{U}_c|=-1.52$; \texttt{singing} $0.95$, $-0.49$; \texttt{hum} $0.95$, $-0.51$; \texttt{laughter\_nonspeech} $0.97$, $-0.25$; \texttt{impulse} $0.98$, $-0.18$). Because \texttt{cv\_kind} sums Gaussian likelihoods in log-space, even single-coordinate slices are non-monotonic: sweeping \texttt{mean\_flux} with all other standardized cues at $0\sigma$ moves \texttt{cv\_kind} from $-2.23$ at $-2\sigma$ (\texttt{music} responsibility $0.62$) to $+2.36$ at $+1\sigma$, then down to $+2.03$ at $+2\sigma$ (\texttt{speech\_noisy} $0.50$). Together, moving from binary LDA to 13 spherical class centers accounts for 72.5\% of the \texttt{EXT-VAL} \texttt{eq5} reduction ($0.2490 \to 0.1743$), and per-class covariance refinement contributes the remaining 27.5\% ($0.1743 \to 0.1460$, further cutting singing FA from $0.178$ to $0.108$).

\subsection{Causal Cue Substitution on the Row~33 Synthetic Voice}
\label{sec:row33}

An inspectable Gaussian scorer also enables direct intervention testing on edge-case failures. Up to commit \texttt{e26a948}, our regression tests used a two-formant, consonant-free synthetic voice in \texttt{tests/synth\_speech.h}. Neural VADs accept that legacy voice as speech: across the six regression A--C clips, median scores are $0.978$--$0.994$ for Silero~v5~\cite{silerovad2024}, $0.818$--$0.985$ for Silero~v6, and $0.537$--$0.756$ for TEN~\cite{tenvad2025}. Phase~3's detector, however, decides only $4\%$--$15\%$ of the clean waveform (failing four assertions if restored into the current test suite), yet decides $97\%$--$99\%$ once white noise is added at 10\,dB SNR (\texttt{LEDGER.md} row~33). For the shipped test suite, we replaced \texttt{tests/synth\_speech.h} with a syllable-rate, multi-formant voice~\cite{peterson1952control} matched to read speech. We then restored the legacy voice from commit \texttt{e26a948} as a diagnostic stimulus: \texttt{old\_clean} (clean, no added noise) vs.\ \texttt{old\_10dB} (10\,dB white noise), 3\,s of voice after 2\,s of noise. Our Python mirror matched the row~32 FP32 \texttt{libcode\_vad.so} within $6.7\times 10^{-6}$ on \texttt{cv\_kind} across 17,500 frames with zero decision mismatches.

\input{figures/fig_row33_trace}

Figure~\ref{fig:row33_trace} traces the smoothed output score $s_t$, frame log-odds \texttt{cv\_kind}, and class responsibilities over time. On \texttt{old\_clean}, onset flux briefly activates \texttt{speech\_clean} and \texttt{flat}, lifting $s_t$ to $0.581$ at $2.21$\,s on the 50\,ms trace. Soon after onset, the L3 context window fills with the slowly drifting, consonant-free vowel: tight harmonic phase lock (\texttt{misfit\_in} $=-2.14\sigma$) and high voicing (\texttt{mean\_voicing} $=+2.28\sigma$) move the frame inside the \texttt{singing} Gaussian, which captures $86.8\%$ mean softmax responsibility across the 300 speech frames (\texttt{music} takes $4.7\%$). Median \texttt{cv\_kind} drops to $-5.07$, pulling $s_t$ below $\mathrm{OFF}=0.061$ and holding the detector off for the rest of the clip ($15.3\%$ decided; $0.9\%$ over 30\,s). Adding 10\,dB white noise (\texttt{old\_10dB}) perturbs harmonic coherence (\texttt{misfit\_in} rises $+1.91\sigma$ to $-0.23\sigma$) and lowers \texttt{mean\_voicing} ($-2.70\sigma$) and \texttt{dev\_flux} ($-2.07\sigma$). That shift drops \texttt{singing} responsibility from $86.8\%$ to $0.3\%$ and lifts total talking responsibility from $7.8\%$ to $87.1\%$ (\texttt{speech\_noisy} $49.0\%$, \texttt{dialogue} $22.4\%$, \texttt{speech\_reverb} $15.7\%$), raising median \texttt{cv\_kind} to $+3.39$ and detection to $97.3\%$.

\begin{table}[t]
\centering
\caption{Bidirectional cue-substitution interventions on the Row~33 legacy voice (300 speech frames, \texttt{old\_clean} $\leftrightarrow$ \texttt{old\_10dB}; row~32 FP32 scorer). Median \texttt{cv\_kind}, smoothed ABI output score $s_t$, decided fraction, and top L4 class are reported for each disjoint cue-group swap.}
\label{tab:row33}
\scriptsize
\setlength{\tabcolsep}{2.4pt}
\begin{tabular}{@{}lrrrl@{}}
\toprule
Intervention & \texttt{kind} & $s_t$ & Dec.\% & Top class (resp.) \\
\midrule
\multicolumn{5}{@{}l}{\textit{From \texttt{old\_10dB} into \texttt{old\_clean}:}} \\
Baseline \texttt{old\_clean} & $-5.07$ & $0.011$ & $15.3$ & \texttt{singing} ($86.8\%$) \\
\, $+$ G1 (motion) & $-0.99$ & $0.088$ & $58.0$ & \texttt{singing} ($67.9\%$) \\
\, $+$ G2 (pitch/harm.) & $-2.65$ & $0.020$ & $10.7$ & \texttt{music} ($79.4\%$) \\
\, $+$ G3 (SNR/active) & $-5.96$ & $0.006$ & $5.0$ & \texttt{singing} ($87.4\%$) \\
\, $+$ G4 (dynamics) & $-9.13$ & $0.005$ & $12.3$ & \texttt{singing} ($86.2\%$) \\
\, $+$ G5 (cepstral) & $-6.07$ & $0.008$ & $12.3$ & \texttt{singing} ($91.0\%$) \\
\, \textbf{$+$ G1 $+$ G2} & $\mathbf{+3.44}$ & $\mathbf{0.926}$ & $\mathbf{100.0}$ & \texttt{speech\_reverb} ($60.2\%$) \\
\midrule
\multicolumn{5}{@{}l}{\textit{Reverse swap: from \texttt{old\_clean} into \texttt{old\_10dB}:}} \\
Baseline \texttt{old\_10dB} & $+3.39$ & $0.443$ & $97.3$ & \texttt{speech\_noisy} ($49.0\%$) \\
\, $+$ G1 (motion) & $-2.75$ & $0.018$ & $3.3$ & \texttt{music} ($59.0\%$) \\
\, $+$ G2 (pitch/harm.) & $-2.14$ & $0.022$ & $20.0$ & \texttt{singing} ($77.0\%$) \\
\, $+$ G3 (SNR/active) & $+3.22$ & $0.930$ & $100.0$ & \texttt{speech\_reverb} ($35.1\%$) \\
\, $+$ G4 (dynamics) & $+4.23$ & $0.457$ & $97.3$ & \texttt{speech\_noisy} ($44.3\%$) \\
\, $+$ G5 (cepstral) & $+2.81$ & $0.408$ & $96.3$ & \texttt{speech\_noisy} ($47.7\%$) \\
\, \textbf{$+$ G1 $+$ G2} & $\mathbf{-10.46}$ & $\mathbf{0.003}$ & $\mathbf{4.3}$ & \texttt{singing} ($86.3\%$) \\
\bottomrule
\end{tabular}
\end{table}

To test which cues drive this reversal, we partitioned all 32 cues into five disjoint groups: G1 spectral motion (9 cues), G2 pitch and harmonic coherence (6 cues), G3 noise/SNR and active gating (10 cues), G4 level dynamics (3 cues), and G5 fast cepstral shape (4 cues), and ran bidirectional cue swaps between \texttt{old\_clean} and \texttt{old\_10dB} over the 300 speech frames (Table~\ref{tab:row33}). Swapping G3, G4, or G5 from \texttt{old\_10dB} into \texttt{old\_clean} leaves the clean voice rejected ($5.0\%$--$12.3\%$ decided, \texttt{singing} $>86\%$). Swapping G1 alone lifts detection to $58.0\%$ while \texttt{singing} stays dominant ($67.9\%$); swapping G2 alone breaks the \texttt{singing} lock only to shift responsibility to \texttt{music} ($79.4\%$). Swapping G1 and G2 together lifts detection from $15.3\%$ to $100.0\%$ (median \texttt{cv\_kind} $-5.07\to+3.44$). In the reverse direction (from \texttt{old\_clean} into \texttt{old\_10dB}), G1 alone already drops detection from $97.3\%$ to $3.3\%$ (shifting top responsibility to \texttt{music} at $59.0\%$), G2 alone drops it to $20.0\%$ (\texttt{singing} $77.0\%$), and G1+G2 together yields $4.3\%$ decided with \texttt{singing} at $86.3\%$ (median \texttt{cv\_kind} $+3.39\to-10.46$), whereas G3, G4, and G5 leave detection at $96.3\%$--$100.0\%$.

This intervention shows both a real limitation and the diagnostic utility of explicit features. Fitting a 13-class Gaussian model to read speech and singing allowed an articulation-rate boundary that misclassifies consonant-free synthetic vowels as singing. Because the cues and class responsibilities are directly observable, however, we can name the competing class (\texttt{singing}) and establish that G1 and G2 are sufficient on this synthetic pair to flip the decision in both directions (other multi-group combinations remain untested).

\subsection{Failure Modes and Engineering Limitations}
\label{sec:frontier}

Comparing \texttt{code-vad} against Silero~v5 and TEN on the \texttt{dev} category matrix marks two domains where current frame-level DSP cues trail neural baselines (both Silero~v5 and TEN on \texttt{real\_world}, and Silero~v5 on \texttt{babble}, where \texttt{code-vad} leads TEN and Silero~v6):

\begin{itemize}[leftmargin=1.3em,itemsep=2pt,topsep=3pt]
\item \textbf{Complex mixed scenes (\texttt{real\_world}).} Within \texttt{real\_world} alone, row~34 INT8 reaches $0.8496$ ROC-AUC (row~32 FP32: $0.8498$, local $\mathrm{FA@5\%miss}=0.4411$), behind both Silero~v5 ($0.9016$, $\mathrm{FA@5\%miss}=0.2983$) and TEN ($0.8946$, $\mathrm{FA@5\%miss}=0.3678$). Per-clip scoring (row~32 FP32) shows that \texttt{code-vad} trails Silero~v5 on 11 of the 12 clips, with the largest gaps on dense background scenes such as \texttt{dev\_real\_world\_001} ($0.7774$ vs.\ $0.9863$, $\Delta=-0.209$) and \texttt{dev\_real\_world\_002} ($0.8620$ vs.\ $0.9768$, $\Delta=-0.115$), while cleaner clips are close (\texttt{dev\_real\_world\_009}: $0.9713$ vs.\ $0.9669$).
\item \textbf{Multi-talker babble (\texttt{babble}).} Across the 15 babble clips, row~34 INT8 reaches $0.7239$ ROC-AUC (ahead of TEN $0.6287$ and Silero~v6 $0.7184$, behind Silero~v5's $0.7790$), trailing Silero~v5 at 10\,dB ($0.8341$ vs.\ $0.9220$) and 5\,dB ($0.7215$ vs.\ $0.7968$) while converging at 0\,dB ($0.6315$ vs.\ $0.6344$). Once background chatter shares vocal-tract acoustics with the target speaker, frame-level voicing and flux struggle to attribute foreground speech. Adding a causal two-cluster foreground level cue (\texttt{LEDGER.md} row~31) raised babble AUC to $0.7556$ at the cost of inflating headline $\mathrm{FA@1\%miss}$ from $0.2343$ to $0.3552$ on broadcast speech. Moreover, as shown in Table~\ref{tab:extval_ablation}, \texttt{fit.py} excludes babble from its 13 \texttt{kind} classes (while including it in \texttt{active}), and omitting the \texttt{kind} branch inside the HMM (\texttt{bypass\_no\_kind\_hmm}) reaches $0.7923$ babble AUC on \texttt{EXT-VAL}, pointing to promising headroom from foreground-attribution cues and babble coverage in \texttt{kind}.
\end{itemize}

%% file: figures/fig_lda_map.tex
\begin{figure}[t]
\centering
\begin{tikzpicture}
\begin{axis}[
    width=\linewidth,
    height=6.0cm,
    xmin=-3.40, xmax=4.70,
    ymin=-2.65, ymax=3.15,
    xlabel={LDA Axis 0 (articulated motion $\leftarrow \;\; \rightarrow$ sustained)},
    ylabel={LDA Axis 1 (voiced $\leftarrow \;\; \rightarrow$ unvoiced)},
    xlabel style={font=\footnotesize},
    ylabel style={font=\footnotesize},
    tick label style={font=\scriptsize},
    grid=major,
    grid style={gray!18, line width=0.3pt},
    legend style={at={(0.5,1.03)}, anchor=south, legend columns=2, font=\scriptsize, fill=white, draw=gray!50, inner sep=2pt, /tikz/every even column/.append style={column sep=8pt}},
    clip=true,
]

\addplot[gray!45, densely dotted, line width=0.5pt, forget plot] coordinates {(0,-2.65) (0,3.15)};
\addplot[gray!45, densely dotted, line width=0.5pt, forget plot] coordinates {(-3.40,0) (4.70,0)};

\addplot[gray!55, densely dashed, line width=0.55pt, forget plot] coordinates {(-0.2997,1.9522) (-0.4396,0.9358)};
\addplot[gray!55, densely dashed, line width=0.55pt, forget plot] coordinates {(-0.2997,1.9522) (0.4302,1.6709)};
\addplot[gray!55, densely dashed, line width=0.55pt, forget plot] coordinates {(-0.2997,1.9522) (0.6857,2.1818)};

\addplot[
    only marks,
    mark=*,
    mark size=2.6pt,
    color=blue!72!black,
    fill=blue!65!cyan!85!black,
] coordinates {
    (-1.2452, -1.0220)
    (-0.8750,  0.0744)
    (-0.9447, -0.0232)
    (-0.2997,  1.9522)
    (-0.5752, -1.2239)
    (-1.3232, -0.3891)
};
\addlegendentry{Talking (6)}

\addplot[
    only marks,
    mark=triangle*,
    mark size=3.1pt,
    color=red!75!black,
    fill=red!75!black,
] coordinates {
    ( 1.6386, -2.1363)
    ( 2.9914, -0.3591)
    (-0.4396,  0.9358)
    ( 0.4302,  1.6709)
    ( 0.6857,  2.1818)
    ( 1.1729,  2.6637)
    ( 4.0391, -0.8957)
};
\addlegendentry{Non-talking (7)}

\node[font=\scriptsize, text=blue!65!black, anchor=east, inner sep=1pt] at (axis cs:-1.36,-1.04) {\texttt{speech\_clean}};
\node[font=\scriptsize, text=blue!65!black, anchor=east, inner sep=1pt] at (axis cs:-1.44,-0.42) {\texttt{dialogue}};
\node[font=\scriptsize, text=blue!65!black, anchor=north west, inner sep=1pt] at (axis cs:-0.48,-1.28) {\texttt{flat}};
\node[font=\scriptsize, text=blue!65!black, anchor=east, inner sep=1pt] at (axis cs:-0.44,1.98) {\texttt{whisper}};

\draw[blue!55!black, line width=0.45pt] (axis cs:-0.8750,0.0744) -- (axis cs:-0.48,0.22);
\node[font=\scriptsize, text=blue!65!black, anchor=west, inner sep=1pt] at (axis cs:-0.46,0.23) {\texttt{speech\_noisy}};

\draw[blue!55!black, line width=0.45pt] (axis cs:-0.9447,-0.0232) -- (axis cs:-1.20,0.25);
\node[font=\scriptsize, text=blue!65!black, anchor=east, inner sep=1pt] at (axis cs:-1.21,0.28) {\texttt{speech\_reverb}};

\node[font=\scriptsize, text=red!70!black, anchor=east, inner sep=1pt] at (axis cs:-0.58,0.95) {\texttt{laughter}};
\node[font=\scriptsize, text=red!70!black, anchor=north west, inner sep=1pt] at (axis cs:0.50,1.56) {\texttt{noise\_steady}};
\node[font=\scriptsize, text=red!70!black, anchor=west, inner sep=1pt] at (axis cs:0.82,2.16) {\texttt{impulse}};
\node[font=\scriptsize, text=red!70!black, anchor=west, inner sep=1pt] at (axis cs:1.31,2.67) {\texttt{noise\_step}};
\node[font=\scriptsize, text=red!70!black, anchor=east, inner sep=1pt] at (axis cs:1.48,-2.14) {\texttt{singing}};
\node[font=\scriptsize, text=red!70!black, anchor=north, inner sep=1pt] at (axis cs:2.99,-0.50) {\texttt{music}};
\node[font=\scriptsize, text=red!70!black, anchor=south, inner sep=1pt] at (axis cs:4.04,-0.73) {\texttt{hum}};

\end{axis}
\end{tikzpicture}
\caption{Centers of the 13 sound classes projected onto the first two LDA axes of the row~32 FP32 L4 table (quantized to INT8 in row~34 with coordinate shift $<0.01$). Dashed segments mark the three nearest neighbors of \texttt{whisper} in 8D LDA space (\texttt{laughter\_nonspeech} $1.99$, \texttt{noise\_steady} $2.02$, \texttt{impulse} $2.23$), all non-talking, while \texttt{flat} sits at the voiced extreme bordering \texttt{singing}. Although the 13 point centers are linearly separable in full 8D space, opposite-group clusters lie close together across both poles of the voicing axis.}
\label{fig:lda_map}
\end{figure}

%% file: figures/fig_row33_trace.tex
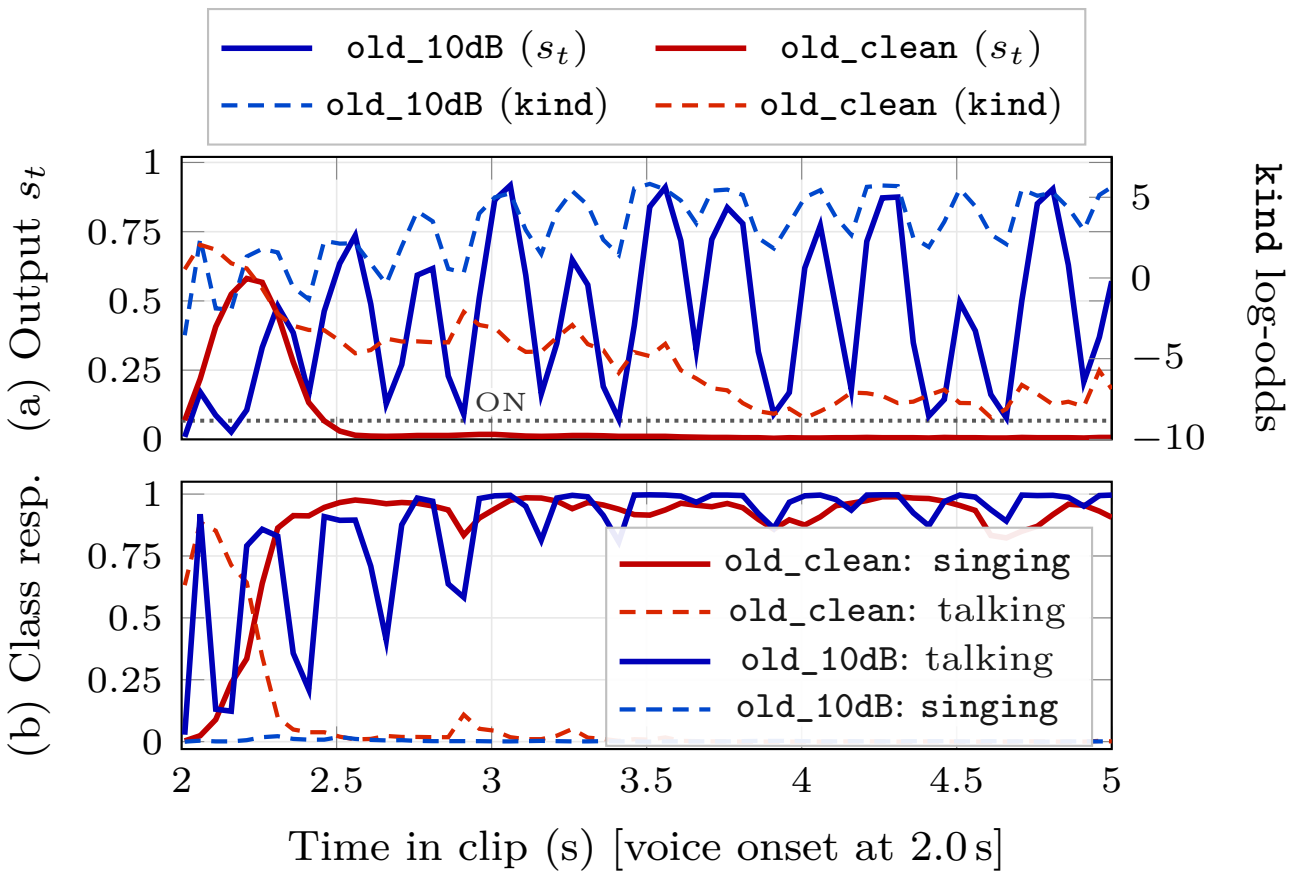
\begin{figure}[t]
\centering
\begin{tikzpicture}

\begin{axis}[
    name=top,
    width=0.88\linewidth,
    height=3.45cm,
    xmin=2.0, xmax=5.0,
    ymin=0.0, ymax=1.02,
    xticklabels={},
    ylabel={(a) Output $s_t$},
    ylabel style={font=\footnotesize},
    ytick={0, 0.25, 0.5, 0.75, 1.0},
    tick label style={font=\scriptsize},
    grid=major,
    grid style={gray!18, line width=0.3pt},
    legend style={
        at={(0.5,1.04)}, anchor=south,
        legend columns=2,
        font=\scriptsize,
        draw=gray!50,
        fill=white,
        inner sep=2pt,
        /tikz/every even column/.append style={column sep=6pt},
    },
    title style={font=\scriptsize},
]
\addplot[black!65, densely dotted, line width=0.75pt, forget plot] coordinates {(2.0,0.0675) (5.0,0.0675)};
\node[font=\tiny, text=black!80, fill=white, fill opacity=0.9, text opacity=1, anchor=south, inner sep=0.8pt] at (axis cs:3.03,0.085) {$\mathrm{ON}$};

\addplot[blue!72!black, line width=1.05pt] coordinates {
        (2.01,0.009) (2.06,0.171) (2.11,0.087) (2.16,0.027) (2.21,0.106) (2.26,0.332)
        (2.31,0.482) (2.36,0.385) (2.41,0.163) (2.46,0.463) (2.51,0.635) (2.56,0.736)
        (2.61,0.489) (2.66,0.128) (2.71,0.270) (2.76,0.593) (2.81,0.617) (2.86,0.229)
        (2.91,0.090) (2.96,0.511) (3.01,0.865) (3.06,0.917) (3.11,0.593) (3.16,0.164)
        (3.21,0.346) (3.26,0.648) (3.31,0.558) (3.36,0.191) (3.41,0.073) (3.46,0.411)
        (3.51,0.840) (3.56,0.910) (3.61,0.718) (3.66,0.322) (3.71,0.722) (3.76,0.837)
        (3.81,0.779) (3.86,0.317) (3.91,0.092) (3.96,0.169) (4.01,0.619) (4.06,0.772)
        (4.11,0.477) (4.16,0.180) (4.21,0.715) (4.26,0.872) (4.31,0.875) (4.36,0.349)
        (4.41,0.084) (4.46,0.144) (4.51,0.495) (4.56,0.392) (4.61,0.162) (4.66,0.078)
        (4.71,0.501) (4.76,0.851) (4.81,0.904) (4.86,0.630) (4.91,0.208) (4.96,0.369)
        (5.00,0.571)
};
\addlegendentry{\texttt{old\_10dB} ($s_t$)}

\addplot[red!75!black, line width=1.05pt] coordinates {
        (2.01,0.069) (2.06,0.219) (2.11,0.407) (2.16,0.524) (2.21,0.581) (2.26,0.567)
        (2.31,0.451) (2.36,0.279) (2.41,0.133) (2.46,0.067) (2.51,0.030) (2.56,0.015)
        (2.61,0.012) (2.66,0.011) (2.71,0.012) (2.76,0.014) (2.81,0.014) (2.86,0.014)
        (2.91,0.016) (2.96,0.018) (3.01,0.018) (3.06,0.015) (3.11,0.012) (3.16,0.011)
        (3.21,0.012) (3.26,0.014) (3.31,0.014) (3.36,0.013) (3.41,0.011) (3.46,0.011)
        (3.51,0.011) (3.56,0.011) (3.61,0.009) (3.66,0.008) (3.71,0.007) (3.76,0.007)
        (3.81,0.006) (3.86,0.006) (3.91,0.004) (3.96,0.006) (4.01,0.005) (4.06,0.005)
        (4.11,0.006) (4.16,0.006) (4.21,0.007) (4.26,0.006) (4.31,0.006) (4.36,0.006)
        (4.41,0.005) (4.46,0.007) (4.51,0.006) (4.56,0.006) (4.61,0.005) (4.66,0.005)
        (4.71,0.007) (4.76,0.006) (4.81,0.006) (4.86,0.006) (4.91,0.005) (4.96,0.007)
        (5.00,0.007)
};
\addlegendentry{\texttt{old\_clean} ($s_t$)}

\addlegendimage{blue!65!cyan!80!black, densely dashed, line width=0.8pt}
\addlegendentry{\texttt{old\_10dB} (\texttt{kind})}
\addlegendimage{red!65!orange!85!black, densely dashed, line width=0.8pt}
\addlegendentry{\texttt{old\_clean} (\texttt{kind})}

\end{axis}

\begin{axis}[
    at={(top.south west)}, anchor=south west,
    width=0.88\linewidth,
    height=3.45cm,
    xmin=2.0, xmax=5.0,
    ymin=-10, ymax=7.5,
    axis y line*=right,
    axis x line=none,
    ylabel={\texttt{kind} log-odds},
    ylabel style={font=\footnotesize, rotate=180, yshift=1pt},
    ytick={-10, -5, 0, 5},
    tick label style={font=\scriptsize},
]
\addplot[blue!65!cyan!80!black, densely dashed, line width=0.8pt] coordinates {
        (2.01,-3.549) (2.06,2.432) (2.11,-1.888) (2.16,-1.961) (2.21,1.328) (2.26,1.798)
        (2.31,1.584) (2.36,-0.590) (2.41,-1.321) (2.46,2.301) (2.51,2.128) (2.56,2.148)
        (2.61,0.892) (2.66,-0.365) (2.71,1.956) (2.76,4.135) (2.81,3.508) (2.86,0.564)
        (2.91,0.336) (2.96,3.993) (3.01,4.995) (3.06,5.247) (3.11,2.971) (3.16,1.477)
        (3.21,4.098) (3.26,5.384) (3.31,4.511) (3.36,2.366) (3.41,1.432) (3.46,5.555)
        (3.51,5.828) (3.56,5.482) (3.61,4.800) (3.66,3.380) (3.71,5.407) (3.76,5.475)
        (3.81,5.139) (3.86,2.475) (3.91,1.829) (3.96,3.376) (4.01,4.986) (4.06,5.438)
        (4.11,3.773) (4.16,2.667) (4.21,5.643) (4.26,5.728) (4.31,5.690) (4.36,2.497)
        (4.41,1.917) (4.46,3.484) (4.51,5.517) (4.56,4.439) (4.61,2.698) (4.66,2.098)
        (4.71,5.495) (4.76,5.092) (4.81,5.293) (4.86,4.342) (4.91,2.968) (4.96,5.139)
        (5.00,5.632)
};
\addplot[red!65!orange!85!black, densely dashed, line width=0.8pt] coordinates {
        (2.01,0.542) (2.06,2.055) (2.11,1.752) (2.16,0.911) (2.21,0.589) (2.26,-0.651)
        (2.31,-2.221) (2.36,-2.958) (2.41,-3.221) (2.46,-3.238) (2.51,-3.892) (2.56,-4.666)
        (2.61,-4.465) (2.66,-3.756) (2.71,-3.935) (2.76,-3.928) (2.81,-3.982) (2.86,-3.992)
        (2.91,-2.105) (2.96,-2.911) (3.01,-3.089) (3.06,-4.000) (3.11,-4.580) (3.16,-4.559)
        (3.21,-3.694) (3.26,-2.916) (3.31,-4.102) (3.36,-4.469) (3.41,-5.873) (3.46,-4.594)
        (3.51,-4.842) (3.56,-4.083) (3.61,-5.715) (3.66,-6.226) (3.71,-6.828) (3.76,-6.961)
        (3.81,-7.754) (3.86,-8.255) (3.91,-8.411) (3.96,-8.093) (4.01,-8.683) (4.06,-8.256)
        (4.11,-7.769) (4.16,-7.099) (4.21,-7.140) (4.26,-7.306) (4.31,-7.750) (4.36,-7.663)
        (4.41,-7.260) (4.46,-6.923) (4.51,-7.745) (4.56,-7.759) (4.61,-8.641) (4.66,-8.112)
        (4.71,-6.627) (4.76,-7.187) (4.81,-7.833) (4.86,-7.667) (4.91,-7.965) (4.96,-5.742)
        (5.00,-6.878)
};
\end{axis}

\begin{axis}[
    name=bot,
    at={(top.south west)}, anchor=north west,
    yshift=-0.28cm,
    width=0.88\linewidth,
    height=3.35cm,
    xmin=2.0, xmax=5.0,
    ymin=-0.03, ymax=1.05,
    xlabel={Time in clip (s) [voice onset at $2.0$\,s]},
    ylabel={(b) Class resp.},
    xlabel style={font=\footnotesize},
    ylabel style={font=\footnotesize},
    ytick={0, 0.25, 0.5, 0.75, 1.0},
    tick label style={font=\scriptsize},
    grid=major,
    grid style={gray!18, line width=0.3pt},
    legend style={
        at={(0.98,0.42)}, anchor=east,
        font=\scriptsize,
        draw=gray!50,
        fill=white,
        fill opacity=0.92,
        inner sep=2pt,
        row sep=-1pt,
    },
]
\addplot[red!75!black, line width=1.05pt] coordinates {
        (2.01,0.003) (2.06,0.024) (2.11,0.089) (2.16,0.236) (2.21,0.335) (2.26,0.639)
        (2.31,0.863) (2.36,0.913) (2.41,0.912) (2.46,0.946) (2.51,0.966) (2.56,0.976)
        (2.61,0.970) (2.66,0.961) (2.71,0.966) (2.76,0.963) (2.81,0.952) (2.86,0.936)
        (2.91,0.834) (2.96,0.903) (3.01,0.940) (3.06,0.975) (3.11,0.985) (3.16,0.984)
        (3.21,0.972) (3.26,0.941) (3.31,0.966) (3.36,0.956) (3.41,0.939) (3.46,0.917)
        (3.51,0.915) (3.56,0.936) (3.61,0.963) (3.66,0.955) (3.71,0.949) (3.76,0.962)
        (3.81,0.945) (3.86,0.898) (3.91,0.858) (3.96,0.896) (4.01,0.875) (4.06,0.908)
        (4.11,0.953) (4.16,0.963) (4.21,0.974) (4.26,0.989) (4.31,0.989) (4.36,0.984)
        (4.41,0.982) (4.46,0.971) (4.51,0.954) (4.56,0.934) (4.61,0.833) (4.66,0.823)
        (4.71,0.850) (4.76,0.870) (4.81,0.917) (4.86,0.959) (4.91,0.955) (4.96,0.931)
        (5.00,0.906)
};
\addlegendentry{\texttt{old\_clean}: \texttt{singing}}

\addplot[red!65!orange!85!black, densely dashed, line width=0.8pt] coordinates {
        (2.01,0.632) (2.06,0.886) (2.11,0.852) (2.16,0.713) (2.21,0.643) (2.26,0.343)
        (2.31,0.098) (2.36,0.049) (2.41,0.038) (2.46,0.038) (2.51,0.020) (2.56,0.009)
        (2.61,0.011) (2.66,0.023) (2.71,0.019) (2.76,0.019) (2.81,0.018) (2.86,0.018)
        (2.91,0.109) (2.96,0.052) (3.01,0.044) (3.06,0.018) (3.11,0.010) (3.16,0.010)
        (3.21,0.024) (3.26,0.051) (3.31,0.016) (3.36,0.011) (3.41,0.003) (3.46,0.010)
        (3.51,0.008) (3.56,0.017) (3.61,0.003) (3.66,0.002) (3.71,0.001) (3.76,0.001)
        (3.81,0.000) (3.86,0.000) (3.91,0.000) (3.96,0.000) (4.01,0.000) (4.06,0.000)
        (4.11,0.000) (4.16,0.001) (4.21,0.001) (4.26,0.001) (4.31,0.000) (4.36,0.000)
        (4.41,0.001) (4.46,0.001) (4.51,0.000) (4.56,0.000) (4.61,0.000) (4.66,0.000)
        (4.71,0.001) (4.76,0.001) (4.81,0.000) (4.86,0.000) (4.91,0.000) (4.96,0.003)
        (5.00,0.001)
};
\addlegendentry{\texttt{old\_clean}: talking}

\addplot[blue!72!black, line width=1.05pt] coordinates {
        (2.01,0.028) (2.06,0.919) (2.11,0.131) (2.16,0.123) (2.21,0.791) (2.26,0.858)
        (2.31,0.830) (2.36,0.357) (2.41,0.211) (2.46,0.909) (2.51,0.894) (2.56,0.895)
        (2.61,0.709) (2.66,0.410) (2.71,0.876) (2.76,0.984) (2.81,0.971) (2.86,0.637)
        (2.91,0.583) (2.96,0.982) (3.01,0.993) (3.06,0.995) (3.11,0.951) (3.16,0.814)
        (3.21,0.984) (3.26,0.995) (3.31,0.989) (3.36,0.914) (3.41,0.807) (3.46,0.996)
        (3.51,0.997) (3.56,0.996) (3.61,0.992) (3.66,0.967) (3.71,0.996) (3.76,0.996)
        (3.81,0.994) (3.86,0.922) (3.91,0.862) (3.96,0.967) (4.01,0.993) (4.06,0.996)
        (4.11,0.978) (4.16,0.935) (4.21,0.996) (4.26,0.997) (4.31,0.997) (4.36,0.924)
        (4.41,0.872) (4.46,0.970) (4.51,0.996) (4.56,0.988) (4.61,0.937) (4.66,0.891)
        (4.71,0.996) (4.76,0.994) (4.81,0.995) (4.86,0.987) (4.91,0.951) (4.96,0.994)
        (5.00,0.996)
};
\addlegendentry{\texttt{old\_10dB}: talking}

\addplot[blue!65!cyan!80!black, densely dashed, line width=0.8pt] coordinates {
        (2.01,0.000) (2.06,0.004) (2.11,0.001) (2.16,0.001) (2.21,0.006) (2.26,0.018)
        (2.31,0.022) (2.36,0.011) (2.41,0.008) (2.46,0.008) (2.51,0.019) (2.56,0.011)
        (2.61,0.007) (2.66,0.005) (2.71,0.006) (2.76,0.003) (2.81,0.002) (2.86,0.002)
        (2.91,0.002) (2.96,0.002) (3.01,0.001) (3.06,0.001) (3.11,0.002) (3.16,0.003)
        (3.21,0.002) (3.26,0.001) (3.31,0.001) (3.36,0.002) (3.41,0.001) (3.46,0.001)
        (3.51,0.000) (3.56,0.001) (3.61,0.001) (3.66,0.001) (3.71,0.001) (3.76,0.001)
        (3.81,0.002) (3.86,0.003) (3.91,0.003) (3.96,0.003) (4.01,0.002) (4.06,0.001)
        (4.11,0.001) (4.16,0.002) (4.21,0.001) (4.26,0.001) (4.31,0.001) (4.36,0.002)
        (4.41,0.002) (4.46,0.002) (4.51,0.001) (4.56,0.001) (4.61,0.002) (4.66,0.001)
        (4.71,0.001) (4.76,0.000) (4.81,0.000) (4.86,0.001) (4.91,0.001) (4.96,0.001)
        (5.00,0.001)
};
\addlegendentry{\texttt{old\_10dB}: \texttt{singing}}

\end{axis}

\end{tikzpicture}
\caption{Frame-by-frame trace of the Row~33 legacy synthetic voice (from commit \texttt{e26a948}, evaluated on the row~32 FP32 scorer, subsampled at 50\,ms). (a)~Smoothed ABI output score $s_t$ (solid, left axis) with onset threshold $\mathrm{ON}=0.0675$ and frame log-odds \texttt{cv\_kind} (dashed, right axis). (b)~L4 softmax responsibilities for \texttt{singing} and the six-class talking sum. On \texttt{old\_clean}, onset flux briefly lifts $s_t$ ($0.581$ at $2.21$\,s) before \texttt{singing} captures $86.8\%$ mean responsibility and shuts the detector off ($15.3\%$ decided). Adding 10\,dB white noise (\texttt{old\_10dB}) drops \texttt{singing} to $0.3\%$ and restores talking responsibility to $87.1\%$ ($97.3\%$ decided).}
\label{fig:row33_trace}
\end{figure}

%% file: sections/07_conclusion.tex
\section{Conclusion}
\label{sec:conclusion}

We presented \texttt{code-vad}, a standalone 1,532-line C99 streaming 16\,kHz conversational voice activity detector arranged in seven strictly lower-triangular layers across 27~files.
Pairing causal DSP cues with an analytically solved, INT8-quantized 13-class regularized QDA scorer (1.29\,KiB table) inside a two-state forward HMM produces a 17.9\,KiB stripped shared library---0.79\% of Silero~v5's ONNX weights and $2.8\times$ smaller than WebRTC~VAD---running at a pure-C real-time factor of 0.00125 ($801\times$ real-time) in a flat 10.47\,KiB state buffer.
On the frozen development split, \texttt{code-vad} substantially outperforms WebRTC~VAD and TEN~VAD on pooled metrics and is competitive with Silero~v5 on FA@5\% (0.0777 vs.\ 0.0887) and ROC-AUC (0.9764 vs.\ 0.9684) while cutting FA@1\% in half (0.2407 vs.\ 0.5127) and reducing singing false alarms by $2.7\times$ (0.0812 vs.\ 0.2210).

Keeping the complete detector in readable C99 makes both its acoustic mechanisms and its edge-case failures directly inspectable.
External validation ablations (FP32 fold refits) show that 72.5\% of the gain from binary LDA to full QDA comes from moving to 13 spherical Gaussians in an 8D subspace, while per-class covariances provide the remaining 27.5\% by tightening boundaries against broader singing, music, and laughter distributions.
A 64-unit MLP trained on the same 25 kind cues lowers \texttt{EXT-VAL} FA@5\% by another 23.2\%, quantifying the remaining headroom of nonlinear boundaries on these cues.
On the clean consonant-free synthetic voice of row~33, class responsibilities and bidirectional cue swaps trace the rejection directly to \texttt{singing} misattribution driven by spectral-motion and harmonic cues.

Three open items guide release preparation and future work.
First, all benchmark results here come from the development split and external validation; one-shot evaluation on the sealed \texttt{holdout} split remains pending before claiming out-of-sample generalization.
Second, neural baselines still lead clearly on cluttered \texttt{real\_world} recordings (both Silero~v5 and TEN) and Silero~v5 leads on multi-talker \texttt{babble} (where \texttt{code-vad} already leads TEN and Silero~v6), pointing toward improved foreground-attribution cues and explicit babble modeling in the \texttt{kind} objective.
Third, replacing integer-lag pitch glide with phase-vocoder $\hat{f}_0$ motion, resolving the trade-off between singing rejection and clean sustained-vowel recall, and refitting the L4 table strictly from permissively licensed audio remain open engineering tasks.